\documentclass[%
 reprint,
superscriptaddress,
nofootinbib,
 amsmath,amssymb,
 aps,
 prd,
]{revtex4-1}

\usepackage{graphicx}
\usepackage{subfigure}
\usepackage[justification=raggedright]{caption}
\usepackage{tabularx}
\usepackage{booktabs}
\usepackage[colorlinks=true,linkcolor=blue,
     urlcolor=blue,
     citecolor=blue,]{hyperref}
\usepackage{enumerate}
\usepackage{mathtools}
\usepackage{tensor}
\usepackage{braket}
\usepackage{wasysym}
\usepackage{mathrsfs}
\usepackage{appendix}
\usepackage{dcolumn}
\usepackage{bm}
\usepackage{enumitem}
\allowdisplaybreaks

\newcommand{\bmt}{{\bm{\theta}}}
\newcommand{\bmxi}{{\bm{\xi}}}
\newcommand{\rmd}{{\rm d}}

\begin{document}

\title{Fractional Bayes Factor in Gravitational-Wave Model Comparisons}

\author{Ziming Wang}
\email[Corresponding author: ]{zwang@pku.edu.cn}
\affiliation{Department of Astronomy, School of Physics, Peking University,
Beijing 100871, China}
\affiliation{Kavli Institute for Astronomy and Astrophysics, Peking University,
Beijing 100871, China}

\author{Junjie Zhao}
\affiliation{Institute for Gravitational Wave Astronomy, Henan Academy of
Sciences, Zhengzhou 450046, China}

\author{Lijing Shao}
\email[Corresponding author: ]{lshao@pku.edu.cn}
\affiliation{Kavli Institute for Astronomy and Astrophysics, Peking University,
Beijing 100871, China}
\affiliation{National Astronomical Observatories, Chinese Academy of Sciences,
Beijing 100101, China}
\begin{abstract}
Bayesian methods are widely used in gravitational-wave (GW) data analysis, with
Bayes factors (BFs) canonically quantifying the relative support for competing
models.  Under weak prior information, the BF can depend strongly on the prior
even when the parameter posteriors are nearly unchanged, especially in searches
for additional physical effects. For the first time, we apply the fractional
Bayes factor (FBF) to GW data analysis, where priors trained  with a fractional
power of the likelihood and models are compared  with the remaining.  In two
examples of testing gravity, the FBF reduces the 100-fold BF variation---across
two orders of magnitude in the uniform prior width---to about twofold with a
training strength near the detection threshold, while retaining appropriate
responses to the injected deviations and noise. We examine how the training
fraction affects model comparison and how to choose it for events with different
signal-to-noise ratios (SNRs). We recommend a logarithmic growth of the squared
training SNR with the total SNR, ensuring consistency under both hypotheses and
preserving the leading asymptotic scaling of the ordinary BF in the high-SNR
limit. Our studies establish the FBF as a practically useful tool for GW model
comparison under weak prior information, thus amending the pitfall from the use
of BFs.
\end{abstract}

\maketitle

\section{Introduction}
Bayesian analysis has become a primary statistical language of
gravitational-wave (GW) astronomy~\cite{Thrane:2018qnx}. Within this framework,
one specifies a prior for physical models and their parameters, and then
combines the prior with the likelihood from observed data to update the
knowledge of them~\cite{Loredo:2012jm}. This framework is widely used in GW data
analysis, including measuring binary parameters from individual
events~\cite{LIGOScientific:2025slb,LIGOScientific:2026wfs}, inferring
compact-binary population properties~\cite{LIGOScientific:2025pvj,
LIGOScientific:2026ctl, Farr:2017uvj}, constraining the neutron-star equation of
state~\cite{LIGOScientific:2018cki}, estimating the Hubble constant with
standard sirens~\cite{LIGOScientific:2017adf}, and testing the general theory of
relativity (GR)~\cite{LIGOScientific:2026fcf, LIGOScientific:2026oim}. A number
of Bayesian inference tools have been well established, including
\texttt{LALInference} and \texttt{Bilby}, to support these
analyses~\cite{Veitch:2014wba,Ashton:2018jfp}.

In addition to parameter estimation, the Bayesian framework also provides a
natural approach to model comparison. The model evidence is the likelihood
averaged over the parameter prior, and the ratio of two model evidences, called
the Bayes factor (BF), quantifies the relative support that the data provide for
the two models~\cite{Kass:1995loi}. However, like other Bayesian quantities, BFs
depend on the adopted priors, which can complicate the interpretation of
model-comparison results, particularly in searching for additional physical
effects whose parameters lack well-motivated prior
information~\cite{OHagan:1995FBF,Trotta:2008qt}. Different broad priors can
yield nearly identical parameter posteriors, while changing the BF by orders of
magnitude and even sometimes reversing the model preference~\cite{Isi:2022cii,
Loredo:2024Bayes}.  In other words, the data may contain enough information to
constrain model parameters, while the model preference can still be clouded by
the uncertainty in the prior choice.  Such prior dependence has been recognized
by the GW community and explicitly discussed in various
contexts~\cite{Fishbach:2017zga, Zic:2022sxd,Gupte:2024jfe,
LIGOScientific:2026fcf}.

Several approaches have been adopted to address this issue, including using
posterior-based quantities that are less sensitive to prior
choices~\cite{Isi:2021iql}, inferring population distributions through
hierarchical inference~\cite{Isi:2019asy,Isi:2022cii,vanHaasteren:2024yzz}, and
calibrating model-comparison statistics against background distributions that
are obtained analytically or numerically~\cite{Vallisneri:2012qq,
Agathos:2013upa}.  However, the posterior only describes parameter uncertainties
within a model, rather than the relative support for competing
models~\cite{Kass:1995loi, Trotta:2008qt}.  Not all model comparisons reduce to
checking whether an additional parameter is consistent with zero. Moreover,
background calibration is problem-specific and may be computationally expensive.
This motivates a simple, direct, evidence-based measure of model preference.

In statistical literature it has long addressed model comparison under weak
prior information~\cite{Consonni:2018prior, Berger:2001Objective,
Llorente:2023SafePriors}.  One main approach is to use part of the data as a
training set to update the initial prior and then compare models using the
remaining data, yielding a partial Bayes factor
(PBF)~\cite{Lempers:1971Posterior, Berger:2004TrainingSamples}. Appropriately
averaging PBFs over different training samples gives the intrinsic Bayes factor
(IBF)~\cite{Berger:1996Intrinsic}.  Similar ideas of using part of the data to
inform priors before model comparison have also been explored in
pulsar-timing-array analyses~\cite{Reardon:2023gzh, Wang:2019xfx,
Meyers:2023nsi, NANOGrav:2024xhc}. However, partitioning the data to obtain a
suitable training set is not straightforward, especially for the continuously
evolving GW waveforms produced by compact binary coalescences.

The fractional Bayes factor (FBF), introduced by \citet{OHagan:1995FBF}, avoids
selecting an actual training subset by training the prior with a fractional
power of the full likelihood and using the remaining likelihood information for
model comparison. Under the large-sample approximation for independent and
identically distributed (i.i.d.) data, the FBF has the same leading asymptotic
structure as its corresponding PBF. By training the prior, the FBF reduces
sensitivity to prior choices, with a single fraction $b$ controlling the amount
of training~\cite{OHagan:1997Properties,Conigliani:2000Sensitivity}.  In
astronomy, the FBF has been applied to statistical simulations of direct
exoplanet imaging~\cite{Smith:2010pz} and to selecting functional forms for the
cosmic expansion history from supernova data~\cite{Bartlett:2023gvh}.

In this work, we present the first application of the FBF to GW data analysis,
investigating its practical performance and training strategies.  Specifically,
we focus on two questions:
\begin{enumerate}[label=(\roman*), topsep=6pt, itemsep=5pt]
    \item How effective is the FBF in GW model comparison?
    \item How should we choose the training fraction in GW applications?
\end{enumerate}
We consider these questions in two examples of testing GR. The first involves a
parametrized deviation in a post-Newtonian (PN) phase coefficient of the
waveform~\cite{Arun:2006yw,Yunes:2009ke}, while the second considers GW
propagation with a massive graviton~\cite{Will:1997bb,Mirshekari:2011yq}.  Our
main findings are as follows:
\begin{enumerate}[label=(\roman*), topsep=6pt, itemsep=5pt]
    \item We find that training at a strength near the detection threshold
    substantially reduces the sensitivity of GW model comparison to the weakly
    specified prior range. In both examples, varying the uniform prior range by
    two orders of magnitude leaves the parameter posteriors nearly unchanged but
    changes the BF by a factor of about $100$; with $b=1\%$, corresponding to an
    effective training signal-to-noise ratio (SNR) of $10$ in our illustrated
    cases, the FBFs obtained with different priors vary by no more than a factor
    of $2$, while preserving the progression of model preference with the
    injected deviation. Across different noise realizations in the PN example,
    the FBFs are found to retain noise-induced fluctuations and maintain the
    discrimination performance of the ordinary BF and the maximum-likelihood
    ratio (LR).  For log-uniform graviton-mass priors, where the BF already has
    weak prior-range dependence, the FBF gives consistent results with slightly
    smaller variation in the upper-bound scan.
    \item Scans of the training fraction further show that a small amount of
    training already substantially reduces prior dependence, while the FBF
    remains stable over a suitable range of $b$. Such scans themselves also
    provide a practical diagnostic of residual prior dependence and training
    sensitivity. We also derive, for the first time, the high-SNR behavior of
    the FBF for GW signals and develop SNR-dependent scaling rules for the
    training fraction. We recommend a prescription in which the squared training
    SNR grows logarithmically with the total SNR.  This choice ensures
    consistency under both hypotheses, preserves the leading asymptotic scaling
    of the ordinary BF, and provides appropriate training SNRs.
\end{enumerate}
These findings provide a theoretical and methodological basis for applying the
FBF to a broader range of GW model-comparison problems.

The remainder of this paper is organized as follows.  Section~\ref{sec:method}
introduces the basic framework of Bayesian model comparison and fractional
training. Section~\ref{sec:applications} presents the two GW applications and
examines the effects of training and noise. Section~\ref{sec:asymptotic} derives
the high-SNR behavior of the BF and the FBF, and discusses training strategies.
Section~\ref{sec:conclusions} gives conclusions and outlook of the study.
Appendix~\ref{app:asymptotic derivations} presents the detailed asymptotic
derivations, including the massive-graviton boundary case.
Appendix~\ref{app:partial training} examines the residual prior-range
sensitivity under partial fractional training using a Gaussian model.
Appendix~\ref{app:stronger training} provides supplementary results for a
larger training fraction.

\section{Bayesian Model Comparison with Fractional Training}
\label{sec:method}

\subsection{Bayesian Inference and Model Evidence}
\label{subsec:bayesian inference}

We first consider the Bayesian inference framework under a single model $M$,
where the posterior distribution of the model parameters $\bm{x}$ is given by
the Bayes' theorem,
\begin{equation}
P(\bm{x}|d,M) = \frac{P(d|\bm{x},M) P(\bm{x}|M)}{P(d|M)} =
\frac{L(d|\bm{x},M)\pi(\bm{x}|M)}{Z_M} \,,
\end{equation}
where $d$ is the observed data, $L(d|\bm{x},M)\equiv P(d|\bm{x},M)$ is the
likelihood as a function of $\bm{x}$, and $\pi(\bm{x}|M) \equiv P(\bm{x}|M)$ is
the prior distribution.  The denominator is called the evidence of the model
$M$,
\begin{equation}
Z_M \equiv P(d|M)= \int L(d|\bm{x},M) \pi(\bm{x}|M) \rmd\bm{x}\,,
\label{eq:evidence definition}
\end{equation}
serving as the normalization factor for the numerator.  Once the likelihood
model and the prior distribution have been specified in the analysis, both the
posterior and the evidence are fully determined. 

In the context of model comparison, the evidence plays a central role as the
marginal likelihood of a model. Given two competing models $M_{\mathrm{I}}$ and
$M_{\mathrm{II}}$, their posterior odds are given by
\begin{equation}
\frac{P(M_{\mathrm{II}}|d)}{P(M_{\mathrm{I}}|d)} =
\frac{P(d|M_{\mathrm{II}})}{P(d|M_{\mathrm{I}})}
\frac{P(M_{\mathrm{II}})}{P(M_{\mathrm{I}})} =
\frac{Z_{\mathrm{II}}}{Z_{\mathrm{I}}}
\frac{P(M_{\mathrm{II}})}{P(M_{\mathrm{I}})}\,.
\end{equation}
Here, $Z_{\mathrm{I}}$ and $Z_{\mathrm{II}}$ are the corresponding model
evidences, each evaluated using the likelihood and parameter prior specified
under that model. The BF is defined as the ratio of two model evidences,
\begin{equation}
B := \frac{Z_{\mathrm{II}}}{Z_{\mathrm{I}}} = \frac{ \displaystyle \int
L(d|\bmxi,M_{\mathrm{II}}) \pi(\bmxi|M_{\mathrm{II}}) \rmd\bmxi }{ \displaystyle
\int L(d|\bmt,M_{\mathrm{I}}) \pi(\bmt|M_{\mathrm{I}}) \rmd\bmt }\,,
\label{eq:BF definition}
\end{equation}
where the second equality explicitly expresses the evidences as integrals over
the corresponding parameter space. With this definition, the posterior odds are
given by the product of the BF and the prior odds. The BF thus summarizes how
the observed data update the relative assessment of the competing models and is
commonly reported separately from the model-level prior odds. A large value of
$B$ indicates strong evidence in the favor of $M_{\mathrm{II}}$ over
$M_{\mathrm{I}}$, and vice versa.

\subsection{Prior-volume Sensitivity of the Bayes Factor}
\label{subsec:prior volume sensitivity}

As the ratio of the marginal likelihoods, the BF provides a principled framework
for Bayesian model comparison. However, it becomes difficult to interpret
reliably when the parameter priors are not well justified.

From Eq.~\eqref{eq:evidence definition}, one finds that the evidence can be
interpreted as the likelihood averaged with respect to the parameter prior.  A
large evidence therefore requires not only a good fit to the data, but also a
high likelihood density over a substantial region of the prior. This averaging
naturally implements an Occam penalty, which balances the goodness of fit
against the effective parameter-space volume required to achieve that fit.  The
Occam penalty also makes the evidence sensitive to the adopted prior volume. If
a prior is broadened into regions where the likelihood is negligible, the
evidence will decrease, even though the likelihood and its best-fitting region
remain unchanged.  As a simple example, we consider a uniform prior over a
parameter $\theta$ within $[-W, W]$ and write the evidence as
\begin{equation}
Z = \frac{1}{2W} \int_{-W}^{W} L(d|\theta,M) \rmd\theta \,.
\end{equation}
If the likelihood is sharply peaked within the prior range, the integral is
approximately independent of $W$, and the evidence scales inversely with the
prior width, $Z \propto W^{-1}$. Such a prior-volume dependence can therefore
propagate to the BF when it does not cancel between the competing model
evidences.

The prior-volume sensitivity of the BF is an inherent consequence of Bayesian
model comparison, yet it makes the BF difficult to interpret when prior
information is weak. In our examples, there may be no principled way to select a
unique width $W$, where a broad range of widths may appear plausible. A range of
plausible widths spanning several orders of magnitude can therefore produce a
comparably broad range of BFs, and may even change the relative ranking of the
models. Notably, for every fixed prior the BF remains mathematically well
defined; the difficulty is that weak prior information does not single out one
preferred prior, and hence does not produce a unique BF. By contrast,
calculating the posterior within a fixed model can be much less sensitive to the
same variation of the prior width. For the uniform prior above,
\begin{equation}
    P(\theta|d,M)
    =
    \frac{L(d|\theta,M)}
    {\displaystyle\int_{-W}^{W}L(d|\theta',M)\rmd\theta'}\,,
    \label{eq:posterior uniform prior}
\end{equation}
where the constant prior density $1/(2W)$ cancels through normalization.  Once
$W$ is sufficiently large to contain the likelihood-supported region, further
increasing the prior width leaves the posterior nearly unchanged.  If one is
only interested in inferring model parameters, this ambiguity in the prior width
is therefore often of little practical consequence. The same is not true for
model comparison: the stability of the posterior with respect to the prior width
does not imply the stability of the corresponding BF. 

This issue becomes particularly transparent for nested models. Consider a
simpler model $M_{\mathrm{I}}$ nested within $M_{\mathrm{II}}$, where the latter
contains an additional parameter $\lambda$, such that $\bmxi=\{\bmt,\lambda\}$
and $M_{\mathrm{I}}$ is recovered at a particular value of $\lambda$.  In many
applications, $\lambda$ parametrizes an additional deviation or subdominant
effect relative to the baseline model. Prior knowledge may then constrain the
effect only qualitatively, for example by suggesting that it should be small,
without providing a well-motivated scale or prior width.  Such weakly
constrained prior scales arise frequently in GW data analysis, including
parametrized tests of GR, searches for subdominant quasinormal modes, and
eccentricity measurements. The sensitivity of the resulting BFs to these prior
choices has been acknowledged~\cite{Isi:2022cii,Cotesta:2022pci,Gupte:2024jfe}.

More generally, constructing priors under weak prior information has been a
longstanding problem in the Bayesian statistics~\cite{Consonni:2018prior}. For a
non-informative or vague prior, the normalization constant is determined by the
adopted parameter range, which may itself be only weakly constrained by the
prior knowledge. Even with a reasonable range, different plausible prior shapes
may still lead to different BFs~\cite{Sinharay:2002Sensitivity,Gupte:2024jfe}.
Such sensitivity can persist in model comparison even when the posterior within
each model is stable with respect to the
prior~\cite{Kass:1995loi,OHagan:1995FBF}.

\subsection{Fractional Training and the Fractional Bayes Factor}
\label{subsec:FBF}

The same weak prior information that complicates BF interpretations also
suggests a possible remedy. One may set aside a small fraction of the data to
train the weakly specified priors, and then use the remaining data to perform
model comparison. Since these priors are only weakly informative, even a modest
training may substantially reduce their differences and produce much more
similar trained priors~\cite{OHagan:1995FBF,Berger:2004TrainingSamples}.  A BF
computed from the remaining data after conditioning on a chosen training sample
is called a PBF~\cite{Lempers:1971Posterior}, while averaging such PBFs over
minimal training samples leads to the IBF~\cite{Berger:1996Intrinsic}.

Here we adopt the FBF introduced by~\citet{OHagan:1995FBF}, which preserves the
same training--comparison strategy without selecting a specific training subset.
More specifically, the training likelihood is constructed by raising the full
likelihood to a fractional power $b$, with $0<b<1$. For i.i.d.\ data, $L^b$ can
be approximately viewed as the likelihood constructed from a subset comprising a
fraction $b$ of the full data. This powered-likelihood construction is
particularly convenient for GW data, where the observations encode a coherent
waveform rather than exchangeable i.i.d. samples.

For the two models $M_{\mathrm{I}}$ and $M_{\mathrm{II}}$ considered above, the
fractionally trained priors are defined as
\begin{equation}
    \begin{aligned}
    \pi_{\mathrm{I}}^{(b)}(\bmt|d) &:= \frac{L(d|\bmt,M_{\mathrm{I}})^b
    \pi(\bmt|M_{\mathrm{I}})}{Z_{\mathrm{I}}(b)}\,,
    \\
    \pi_{\mathrm{II}}^{(b)}(\bmxi|d) &:= \frac{L(d|\bmxi,M_{\mathrm{II}})^b
    \pi(\bmxi|M_{\mathrm{II}})}{Z_{\mathrm{II}}(b)}\,,
    \end{aligned}
    \label{eq:trained priors}
\end{equation}
where the normalization constants, $Z_{\mathrm{I}}(b)$ and $Z_{\mathrm{II}}(b)$,
are given by
\begin{equation}
    \begin{aligned}
    Z_{\mathrm{I}}(b) &:= \int L(d|\bmt,M_{\mathrm{I}})^b
    \pi(\bmt|M_{\mathrm{I}}) \rmd\bmt\,,
    \\
    Z_{\mathrm{II}}(b) &:= \int L(d|\bmxi,M_{\mathrm{II}})^b
    \pi(\bmxi|M_{\mathrm{II}}) \rmd\bmxi\,.
    \end{aligned}
    \label{eq:powered evidence}
\end{equation}
The complementary likelihood power, $1-b$, is then used to evaluate the
fractional evidences under the trained priors,
\begin{equation}
    \begin{aligned}
    Z_{\mathrm{I}}^{\mathrm{F}}(b) &:= \int L(d|\bmt,M_{\mathrm{I}})^{1-b}
    \pi_{\mathrm{I}}^{(b)}(\bmt|d) \rmd\bmt\,,
    \\
    Z_{\mathrm{II}}^{\mathrm{F}}(b) &:= \int L(d|\bmxi,M_{\mathrm{II}})^{1-b}
    \pi_{\mathrm{II}}^{(b)}(\bmxi|d) \rmd\bmxi\,.
    \end{aligned}
    \label{eq:fractional evidence}
\end{equation}
In a direct analogy with the BF, the FBF is defined as
\begin{equation}
    B^{\mathrm{F}}(b) :=
    \frac{Z_{\mathrm{II}}^{\mathrm{F}}(b)}{Z_{\mathrm{I}}^{\mathrm{F}}(b)}\,.
    \label{eq:FBF definition}
\end{equation}
Using Eqs.~\eqref{eq:trained priors}--\eqref{eq:fractional evidence}, this can
equivalently be expressed as
\begin{equation}
    B^{\mathrm{F}}(b) = \frac{Z_{\mathrm{II}}(1) /Z_{\mathrm{II}}(b)
    }{Z_{\mathrm{I}}(1) /Z_{\mathrm{I}}(b)}\,,
    \label{eq:FBF calculation}
\end{equation}
where $Z_{\mathrm{I}}(1)= Z_{\mathrm{I}}$ and
$Z_{\mathrm{II}}(1)=Z_{\mathrm{II}}$ are the ordinary evidences for the two
models. Thus, in practice, the FBF can be evaluated directly from the evidences
associated with the full and powered likelihoods, without explicitly
constructing the trained priors. In addition, the fractional training leaves the
final posterior unchanged, since updating the trained prior with $L^{1-b}$
exactly recovers the posterior obtained from the original prior and the full
likelihood $L$. 

We again take the uniform-prior example above to illustrate how FBF reduces the
prior-volume sensitivity. For $\pi(\theta|M)=1/(2W)$ on $[-W,W]$, the trained
prior is
\begin{equation}
\pi^{(b)}(\theta|d,M) = \frac{L(d|\theta,M)^b}{\displaystyle\int_{-W}^{W}
L(d|\theta',M)^b \rmd\theta'}\,.
\label{eq:trained prior uniform}
\end{equation}
As in Eq.~\eqref{eq:posterior uniform prior}, the prior normalization factor
cancels exactly. Therefore, once the region supported by $L^b$ is well contained
within $[-W,W]$, the trained prior becomes largely insensitive to the prior
width $W$. Notably, this condition is plausible, since we are precisely focusing
on the regime where $L$ is already sufficiently concentrated and the posterior
is insensitive to the prior width. Hence, for a sufficiently large but still
fractional $b$, $L^b$ can remain narrow enough to effectively train the prior.

The training fraction $b$ controls the trade-off between prior training and
model discrimination, and introduces an additional choice when calculating the
FBF~\cite{OHagan:1995FBF}. Increasing $b$ strengthens the prior training at the
cost of reducing the information retained for model comparison. When $b\to0$,
there is essentially no training, and the FBF reduces to the ordinary BF. As
$b\to1$, no information remains for comparing the models, and the FBF approaches
unity. 

At first sight, this may appear merely to transfer the arbitrariness in weak
prior specification to the choice of the training fraction. There are, however,
several fundamental differences:
\begin{enumerate}[label=(\Roman*), topsep=6pt, itemsep=5pt]
\item The training fraction $b$ does not encode additional prior information and
needs not be specified a priori. Instead, it only controls how the likelihood
information is used between prior training and model discrimination.  One can
therefore scan over $0<b<1$ and obtain the FBF's variation as a diagnostic.
\item To retain as much information as possible for model comparison, $b$ is
expected to be kept as small as possible while still effectively training the
prior family, similar to the use of minimal training samples in the 
IBF~\cite{Berger:1996Intrinsic}. In the GW tests of Sec.~\ref{sec:applications},
we find that a training likelihood with an effective signal strength near the
detection threshold is sufficient to train priors whose widths span several
orders of magnitude. The resulting FBF spread is much smaller than that of the
ordinary BF.
\item As the total information in the data increases, $b$ can be chosen so that
the amount of training information continues to grow while its fraction of the
total becomes negligible~\cite{OHagan:1995FBF}. In Sec.~\ref{sec:asymptotic}, we
propose practical strategies for GW data analysis, for which the FBF and the
ordinary BF exhibit the same asymptotic orders in the SNR.
\end{enumerate}

As a summary, we focus on the regime where a family of plausible priors yield
similar posteriors, while the BF is sensitive to the particular prior adopted.
Since selecting a particular one constitutes an additional specification beyond
the available prior knowledge, such a prior-sensitive BF is difficult to
interpret as a reliable measure of model preference. Fractional training instead
acts across the whole family to suppress this dependence, making the
model-comparison indicator, namely the FBF, driven more by its behaviors stable
across all plausible priors.

\section{Applications to Tests of Gravity}
\label{sec:applications}
\subsection{Likelihood and Training Signal-to-Noise Ratio}

In GW data analysis, the data are regarded as the sum of the GW signal and the
detector noise. For a network of detectors, we use boldface to denote network
quantities, e.g., ${\bm d}$, and a subscript $k$ to denote quantities in the
$k$-th detector, e.g., $d_k$. Assuming that the noise in each detector is
stationary, Gaussian with zero mean, and independent between detectors, the
network likelihood is expressed as~\cite{Finn:1992wt,Thrane:2018qnx}
\begin{equation}
L({\bm d}|\bmt) \propto \exp\Big\{-\frac{1}{2}({\bm d}-{\bm h},{\bm d}-{\bm
h})\Big\}\,,
\label{eq:GW likelihood}
\end{equation}
where $\bmt$ denotes the parameters of the signal model $\bm h$, and the network
inner product is defined as the sum of the individual detector inner products, 
\begin{equation}
({\bm u},{\bm v}) := \sum_k (u_k,v_k)_k \,.
\end{equation}
For any two data streams $\bm u$ and $\bm v$, the inner product in the $k$-th
detector is defined by
\begin{equation}
(u_k,v_k)_k := 4 \Re \int_{0}^{\infty} \frac{u_k^{*}(f) v_k(f)}{S_{n,k}(f)} \rmd
f\,,
\label{eq:inner product}
\end{equation}
where $S_{n,k}(f)$ is the one-sided power spectral density (PSD) of the noise in
the $k$-th detector, and $u_k(f)$ and $v_k(f)$ are the corresponding
frequency-domain representations.  The (optimal) squared network SNR of a signal
$\bm h$ is defined by
\begin{equation}
\rho^2 := ({\bm h},{\bm h}) = \sum_k (h_k,h_k)_k = \sum_k \rho_k^2\,,
\end{equation}
where $\rho_k^2:=(h_k,h_k)_k$ is the
corresponding SNR squared in the $k$-th detector.

Based on the above GW likelihood (\ref{eq:GW likelihood}), the training
likelihood with fractional power $b$ is 
\begin{equation}
L({\bm d}|\bmt)^b
\propto
\exp\Big\{-\frac{b}{2}({\bm d}-{\bm h},{\bm d}-{\bm h})\Big\}\,,
\end{equation}
where $b$ directly rescales the inner product. Hence, it is convenient to
characterize the training strength by an effective training SNR,
\begin{equation}
\rho_{\mathrm{train}} := \sqrt{b}\,\rho\,.
\label{eq:training SNR}
\end{equation}
As discussed further in Sec.~\ref{sec:asymptotic}, in the regular high-SNR
regime $\rho^2$ plays the role of the sample size $n$ for i.i.d. data.
Similarly, $\rho_{\mathrm{train}}^2=b\rho^2$ is analogous to the effective
training sample of size $bn$.

In the following applications, we consider parametrized tests of GR, where the
non-GR model extends GR by introducing additional deviation parameters. These
are nested-model comparisons as introduced in Sec.~\ref{subsec:prior volume
sensitivity}. We denote the GR and non-GR models as $M_{\mathrm{I}}$ and
$M_{\mathrm{II}}$, respectively, and consistently report the BF and FBF of the
non-GR model against GR.

\subsection{Parametrized Post-Newtonian Tests}
\label{subsec:PN test}

\begin{figure*}[t]
\centering
\includegraphics[width=0.95\textwidth]{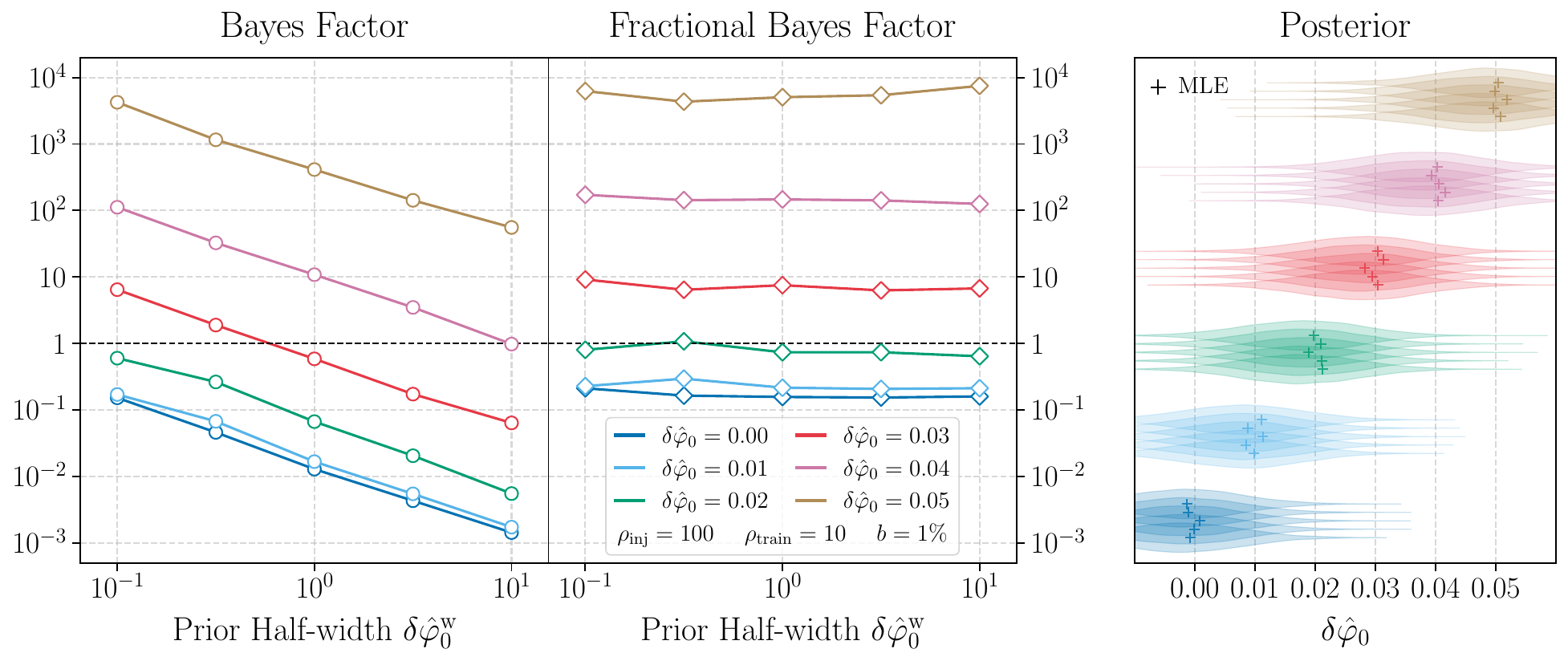}
\caption{BFs (left), FBFs (middle), and posteriors (right) for the 0PN deviation
parameter $\delta\hat{\varphi}_0$ in a controlled parametrized-GR study, where
the prior half-width $\delta\hat{\varphi}_0^{\mathrm{w}}$ is varied from
$10^{-1}$ to $10^1$. The injected signal has a network SNR of
$\rho_{\mathrm{inj}}=100$, and different injected deviations are plotted in
different colors. The FBF is calculated with a training fraction $b=1\%$,
corresponding to a training SNR of $\rho_{\mathrm{train}}=10$. The uncertainties
in the BFs and FBFs are below $0.1\,\mathrm{dex}$ and omitted; the posterior
range is restricted for clarity. The sample with the maximum likelihood in the
posterior is marked by cross. }
\label{fig:dchi0 zn 001}
\end{figure*}

Parametrized tests of the post-Newtonian (PN) phasing provide a generic way to
search for deviations from GR by allowing the PN phase coefficients to depart
from their GR predictions~\cite{Arun:2006yw,Mishra:2010tp}. This approach is
closely related to the broader parametrized post-Einsteinian framework and has
been widely used in GW tests of GR~\cite{Yunes:2009ke, LIGOScientific:2026fcf,
LIGOScientific:2026oim}. Here we consider a single deviation in the
leading-order (0PN) phase coefficient,
\begin{equation}
\varphi_0 \rightarrow
\left(1+\delta\hat{\varphi}_0\right)\varphi_0^{\mathrm{GR}}\,,
\end{equation}
where $\varphi_0$ and $\varphi^{\mathrm{GR}}_0$ are the 0PN phase coefficients
in the non-GR and GR models, respectively; $\delta\hat{\varphi}_0$ controls the
fractional deviation from GR, and the GR model is recovered at
$\delta\hat{\varphi}_0=0$.

As an example, we consider injections of a representative near-equal-mass,
non-spinning binary black-hole system with detector-frame component masses
$m_1=38\,M_\odot$ and $m_2=33\,M_\odot$. The sky location and orientation are
fixed at $(\alpha,\delta,\psi,\iota)=(2.0,-1.2,1.4,2.6)\,{\mathrm{rad}}$, with
$\Delta t_c=0$ relative to a reference GPS time $t_{\mathrm{GPS}}=1126259462$,
and $\phi_c=3.34\,{\mathrm{rad}}$. We generate the signal using the
\textsc{IMRPhenomXAS} waveform model~\cite{Pratten:2020fqn} in an H1--L1--V1
network, adopting the updated Advanced LIGO design
sensitivity~\cite{Barsotti:2018T1800044} for H1 and L1 and the Advanced Virgo
design sensitivity~\cite{Manzotti:2012uw} for V1. We set the luminosity distance
to $d_L=354\,{\mathrm{Mpc}}$, yielding a network SNR of $\rho_{\mathrm{inj}}=
100$. Such a signal strength is already comparable to the loudest current
observations. For comparison, GW250114 was observed with a network
matched-filter SNR of about $80$, with detector-frame component masses of
approximately $37\,M_\odot$ and $35\,M_\odot$ at $d_L =
403\,{\mathrm{Mpc}}$~\cite{LIGOScientific:2025rid}.

When performing the inference, for simplicity we only allow the chirp mass
$\mathcal{M}$, symmetric mass ratio $\eta$, coalescence-time offset $\Delta
t_c$, coalescence phase $\phi_c$, and the deviation parameter
$\delta\hat{\varphi}_0$ to vary, while fixing the other parameters to their
injected values. That is, we take $\bmt=\{\mathcal{M},\eta,\Delta t_c,\phi_c\}$
for the GR model $M_{\mathrm{I}}$ and $\bmxi=\{\mathcal{M},\eta,\Delta
t_c,\phi_c,\delta\hat{\varphi}_0\}$ for the non-GR model $M_{\mathrm{II}}$.  For
the common parameters, we adopt the same uniform priors on
$\mathcal{M}\in[29,33]\,M_\odot$, $\eta\in[0.05,0.25]$, $\Delta t_c\in
[-0.01,0.01]\,{\mathrm{s}}$, and $\phi_c\in[0,2\pi)$. These priors are broad and
uniform over the region supported by the full likelihood.  For the deviation
parameter, we consider a uniform prior on $\delta\hat{\varphi}_0$ over a range
$[-\delta\hat{\varphi}_0^{\mathrm{w}},\delta\hat{\varphi}_0^{\mathrm{w}}]$,
where the half-width $\delta\hat{\varphi}_0^{\mathrm{w}}$ is varied to explore
the prior-volume sensitivity of the BF and FBF. We calculate the posteriors and
evidences using the \texttt{Bilby}~\cite{Ashton:2018jfp} implementation of the
\texttt{nessai} sampler~\cite{Williams:2021qyt, Williams:2023ppp,
Williams:2025nessai0140}. The FBF is evaluated based on Eq.~\eqref{eq:FBF
calculation}, where the evidences of the full and powered likelihoods are
obtained from independent runs.  The uncertainties are estimated from the
evidence errors reported by the sampler.

In Fig.~\ref{fig:dchi0 zn 001}, we compare the ordinary BFs, FBFs, and
$\delta\hat{\varphi}_0$ posteriors for different injected deviations and prior
half-widths. All data are injected with zero-noise realizations.  The posteriors
obtained with different $\delta\hat{\varphi}_0^{\mathrm{w}}$ are nearly
indistinguishable, apart from minor sampling fluctuations. In contrast, the
ordinary BF scales approximately inversely with the prior half-width, decreasing
by about two orders of magnitude as $\delta\hat{\varphi}_0^{\mathrm{w}}$
increases from $10^{-1}$ to $10^1$, as expected from the prior-volume
sensitivity discussed in Sec.~\ref{subsec:prior volume sensitivity}. The same
scaling implies that a wider span of $1/\delta\hat{\varphi}_0^{\mathrm{w}}$
would lead to a correspondingly larger spread in the BF. The FBF, on the other
hand, is much less sensitive across the tested prior widths with a training
fraction $b=1\%$, corresponding to a training SNR of $\rho_{\mathrm{train}}=10$.

After the substantial reduction of the prior-volume sensitivity, the absolute
values of the FBF also exhibit a natural progression with the injected
deviation, qualitatively consistent with the inferred posteriors. For
$\delta\hat{\varphi}_0=0$ and $0.01$, the GR value lies well within the bulk of
the posterior and the FBF favors GR; at $\delta\hat{\varphi}_0=0.02$, the FBF is
close to unity as the GR value moves toward the posterior tail. For larger
deviations, the GR value moves further into the tail and the FBF favors the
non-GR model. While the ordinary BFs show the same overall progression for each
fixed prior range, their absolute scale remains strongly dependent on the prior
width and can even lead to incorrect model preferences.

We highlight the $\delta\hat{\varphi}_0=0.03$ injection as a particularly
illustrative case. As the prior half-width increases from $10^{-1}$ to $10^1$,
the BF decreases from about $6$ to $1/15$ and reverses the model preference.
Meanwhile, the posterior remains nearly unchanged, placing the GR value near the
$0.4\%$ percentile for all considered prior ranges. Although itself is not a
model-comparison statistic, the posterior provides an intuitive diagnostic of
the inferred deviation in this simple controlled single-deviation test. By
contrast, the FBF varies only weakly across the same prior range and remains
above unity, giving a stable preference for the non-GR model.  For reference,
GW250114, which is consistent with GR, constrained the 0PN deviation at the
level of $|\delta\hat{\varphi}_0|\sim0.03$--$0.04$, while the corresponding FTI
and TIGER analyses adopted broad uniform priors with half-widths of $20$ and
$5$, respectively~\cite{LIGOScientific:2026oim}. At this deviation scale, the
ordinary BF in our example can yield different model preferences depending on
the adopted prior width.

\begin{figure}[t]
\centering
\includegraphics[width=0.48\textwidth]{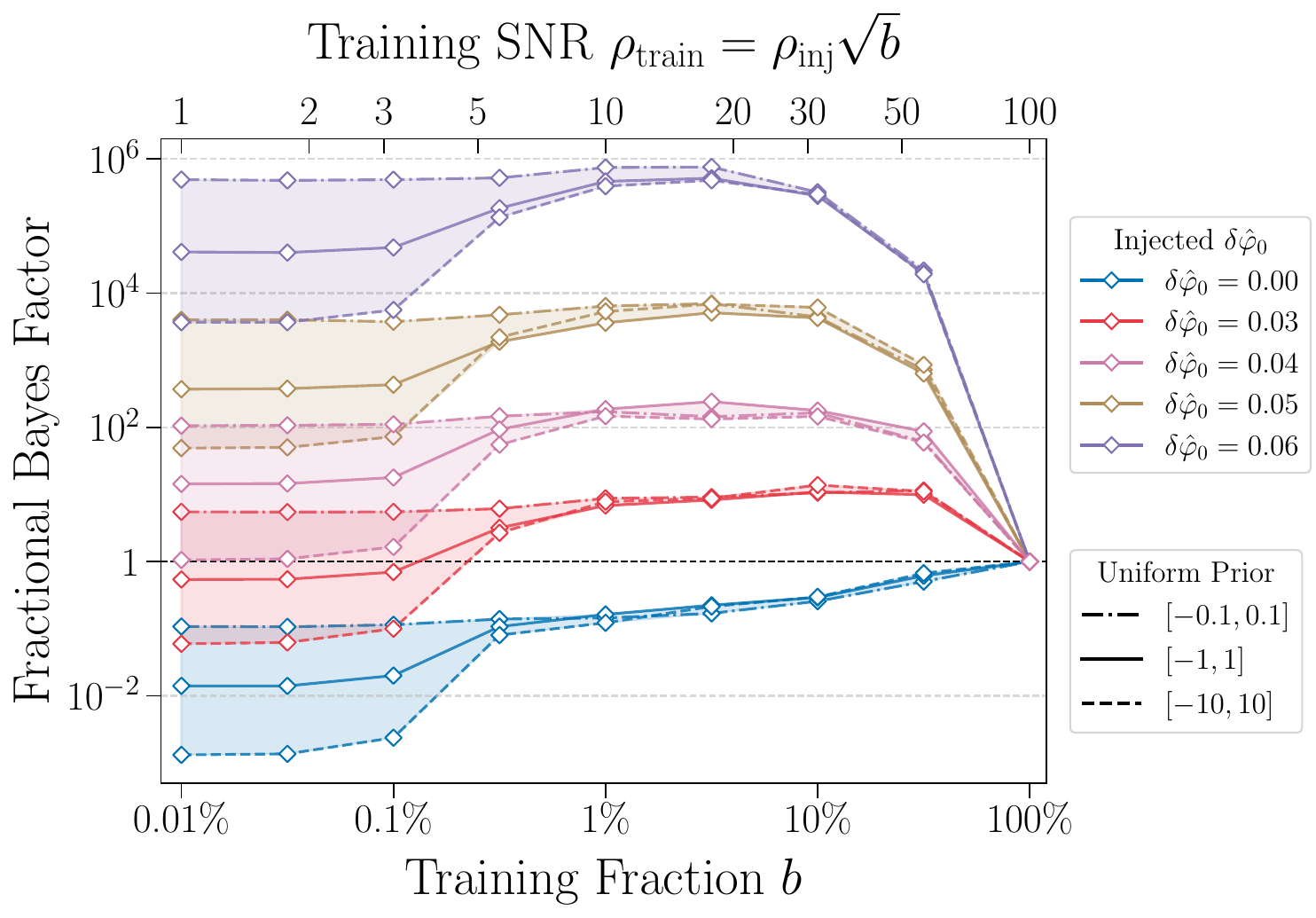}
\caption{Dependence of the FBF on the training fraction $b$ for the
0PN-deviation GR test. Different colors denote different injected values of
$\delta\hat{\varphi}_0$, while different line styles correspond to the three
prior half-widths: $\delta\hat{\varphi}_0^{\mathrm{w}}=10^{-1}$, $1$, and $10$.
The shaded regions indicate the range spanned by the three prior widths at each
$b$. The upper axis shows the corresponding training SNR,
$\rho_{\mathrm{train}}=\sqrt{b}\rho_{\rm inj}$, for $\rho_{\rm inj}=100$. As in
Fig.~\ref{fig:dchi0 zn 001}, the numerical uncertainties in the FBFs are below
$0.1\,\mathrm{dex}$ and are omitted for clarity. At $b=1$, the FBF is unity by
definition, $B^{\mathrm{F}}(1)=1$, rather than obtained from an independent
sampling run.}
\label{fig:dchi0 training fraction choice}
\end{figure}

Next, we examine how the FBF and its prior-width dependence vary with the
training fraction $b$. The data are still injected with zero-noise realizations
to avoid the confounding effects of noise fluctuations. In Fig.~\ref{fig:dchi0
training fraction choice}, we show the FBFs for different injected deviations
and three representative prior half-widths: $\delta \hat{\varphi}_0^{\mathrm{w}}
=10^{-1}$, $1$, and $10$. In the undertrained regime around $b\sim0.01\%$, the
FBFs retain a BF-like spread of about two orders of magnitude across the prior
widths. This spread decreases rapidly as $b$ increases. At $b=1\%$, the largest
spread over the three prior widths, for a fixed injected deviation, is reduced
to about $0.1$--$0.3\,\mathrm{dex}$, corresponding to a factor of approximately
$1.3$--$2$. As $b$ is further increased, the spread across prior widths
generally shrinks, while all FBFs eventually approach unity as $b\to1$, when no
information remains for model comparison. In addition, the FBF itself needs not
vary monotonically with $b$, which qualitatively arises from the changing
balance between the likelihood-ratio contribution and the Occam penalty. This
behavior is further discussed under regular asymptotic conditions in
Sec.~\ref{sec:asymptotic}.

Based on the behavior of the FBFs in Fig.~\ref{fig:dchi0 training fraction
choice}, we can now discuss the practical choice of the training fraction $b$.
In analogy with the minimal-training-sample idea~\cite{Berger:1996Intrinsic},
one hopes to find a minimal $b$ for which $L^b$ sufficiently trains the
considered prior family, while retaining as much information as possible for
model comparison. In practice, however, there is no unique threshold to define
when a prior is sufficiently trained, and hence no sharply defined minimal $b$.
In the present example, at $b=0.1\%$ the FBF for the broadest prior,
$\delta\hat{\varphi}_0^{\mathrm{w}}=10$, already changes noticeably from its
value at $b=0.01\%$, whereas that for the narrowest prior,
$\delta\hat{\varphi}_0^{\mathrm{w}}=0.1$, changes much less. This illustrates
that wider priors can generally be trained with less information, since the
powered likelihood can become concentrated more easily relative to their prior
widths.  More generally, the required amount of training depends on how strongly
the data constrain the additional deviation parameter relative to the considered
prior ranges, and therefore may vary between different models and prior choices.

For the present $\rho_{\rm inj}=100$ example, $b=1\%$, corresponding to
$\rho_{\mathrm{train}}=10$, already strongly suppresses the prior-width
dependence, and we therefore use it as a useful reference choice in
Fig.~\ref{fig:dchi0 zn 001}. We also consider a somewhat larger training
fraction, $b=8\%$, corresponding to $\rho_{\mathrm{train}}\simeq28$, using
independent sampling runs. Compared with the $b=1\%$ case, the spread of the
FBFs across the prior widths is further reduced to about $0.1\,\mathrm{dex}$.
Averaging the FBF arithmetically over the five prior widths for each injection
gives a maximum ratio of approximately $2.5$ between the $b=8\%$ and $b=1\%$
results. These variations are both much smaller than the two-orders-of-magnitude
prior-width dependence of the BF. The corresponding results are shown in
Fig.~\ref{fig:dchi0 zn 008} of Appendix~\ref{app:stronger training}. Toward a
smaller $b$, as seen from the subpercent region of Fig.~\ref{fig:dchi0 training
fraction choice}, even training fractions below the representative $b\sim1\%$
level can already substantially reduce the prior-width dependence relative to
the BF.  This gradual behavior under partial training is further illustrated
analytically with a Gaussian toy model in Appendix~\ref{app:partial training}.

The above results suggest that, at least for the examples considered here, there
exists a practical range of training fractions, with $\rho_{\mathrm{train}}$ of
order $10$, over which the prior-width dependence is strongly reduced while the
resulting FBFs remain stable against moderate changes in $b$. More generally,
rather than selecting a single value of $b$, one may directly report the full
$B^{\mathrm{F}}(b)$ dependence, as in Fig.~\ref{fig:dchi0 training fraction
choice}, to display the model-comparison result across different levels of
training. Beyond an individual event, additional asymptotic considerations arise
when constructing a common $b(\rho)$ prescription for a sequence of signals with
different SNRs, which will be discussed in Sec.~\ref{sec:asymptotic}.

\begin{figure}[t]
\centering
\includegraphics[width=0.48\textwidth]{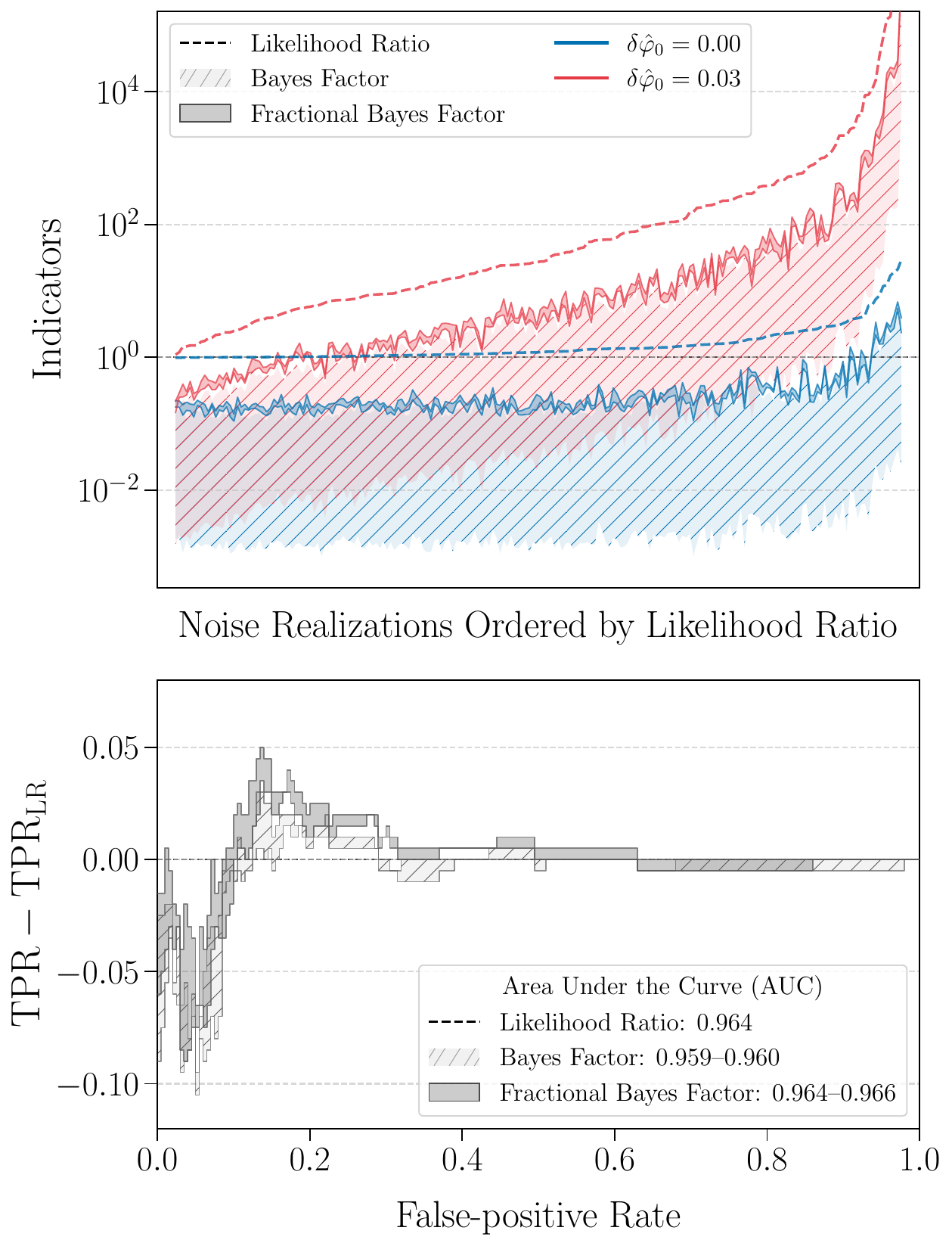}
\caption{Noise-realization comparison of the LR, BF, and FBF for 200 paired
Gaussian-noise realizations of the $\delta\hat{\varphi}_0=0$ (blue) and $0.03$
(red) injections at $b=1\%$. In the upper panel, realizations are ordered by the
maximum-LR (dashed curves), while the hatched and shaded bands show the ranges
of the BF and FBF, respectively, over the three prior half-widths:
$\delta\hat{\varphi}_0^{\mathrm{w}}=0.1$, $1$, and $10$. The lower panel
compares their ROC performances at matched false-positive rates, showing the
difference in the true-positive rate (TPR) relative to the LR; the corresponding
AUC values are also indicated.}
\label{fig:noise lr bf fbf}
\end{figure}

\begin{figure*}[t]
\centering
\includegraphics[width=0.95\textwidth]{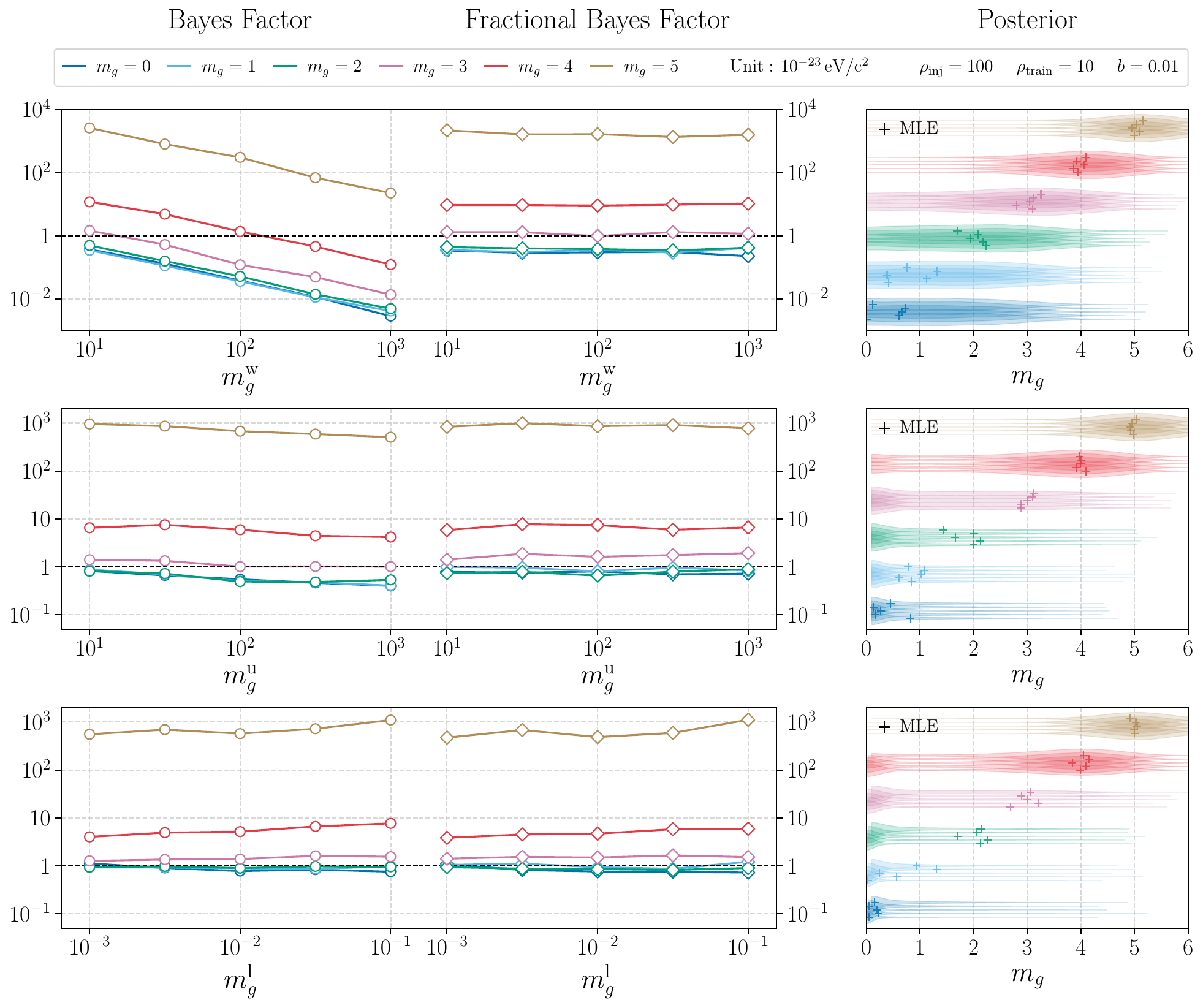}
\caption{BFs (left), FBFs (middle), and posteriors (right) for the
massive-graviton tests with different prior specifications. From top to bottom,
the rows show a uniform prior with varying upper bound, a log-uniform prior with
varying upper bound, and a log-uniform prior with varying lower bound. Different
colors denote the injected graviton masses $m_g=0,1,\ldots,5$ in the unit of
$10^{-23}\,{\mathrm{eV}}/c^2$. The FBFs are evaluated at $b=1\%$, corresponding
to $\rho_{\mathrm{train}}=10$ for $\rho_{\mathrm{inj}}=100$. Crosses in the
posterior panels mark the maximum-likelihood samples.  
}
\label{fig:mg prior}
\end{figure*}

The above results are based on zero-noise realizations. In the upper panel of
Fig.~\ref{fig:noise lr bf fbf}, we show the BFs and FBFs at $b=1\%$ over 200
paired Gaussian-noise realizations for each of the injections
$\delta\hat{\varphi}_0=0$ and $0.03$, using three prior half-widths
$\delta\hat{\varphi}_0^{\mathrm{w}}=0.1$, $1$, and $10$. The results are sorted
by the corresponding maximum-LR, which is defined as the ratio of the maximum
likelihoods under the two models. We estimate each maximum likelihood using the
largest likelihood among the nested samples.  The LR curve and its
receiver-operating-characteristic (ROC) comparison use the non-GR runs with
prior half-width $\delta \hat{\varphi}_0^{\mathrm{w}} =1$.  The ordinary BF
retains a $\sim 2\,{\mathrm{dex}}$ spread across the three prior widths
throughout the noise realizations, while the FBF reduces this cross-prior spread
to less than $0.4\,{\mathrm{dex}}$ at its maximum and to a median spread of
about $0.1\,{\mathrm{dex}}$ for both injections. At the same time, the FBFs
retain realization-to-realization fluctuations and broadly follow the LR
ordering, similarly to the BFs. As a numerical example, for $\delta
\hat{\varphi}_0^{\mathrm{w}} =1$, the Pearson correlation coefficients between
the logarithmic BF and FBF values are $0.9895$ and $0.9993$ for the
$\delta\hat{\varphi}_0=0$ and $0.03$ injections, respectively.

The lower panel further compares the discrimination performance of the LR, BF,
and FBF through their ROC curves. The comparison is made at matched
false-positive rates, with the panel showing the difference in true-positive
rate relative to the LR. All three statistics show very similar overall
performance, with areas under the curve (AUCs) of $0.964$ for the LR,
$0.959$--$0.960$ for the BF, and $0.964$--$0.966$ for the FBF across the three
prior widths.  This is an important distinction: fractional training suppresses
the variation induced by the vague prior width while retaining the statistical
variation carried by the data themselves. The comparable ROC performance further
shows that this reduction does not come with an appreciable loss of
discrimination between the two injected hypotheses in this example.

\subsection{Massive-Graviton Tests}
\label{subsec:massive graviton}

Another important class of GR tests is based on the propagation of GWs over
cosmological distances, in which deviations from the GR dispersion relation are
phenomenologically parameterized~\cite{LIGOScientific:2016lio,
LIGOScientific:2026oim}. Among these tests, the massive-graviton test is a
particularly well-motivated example, for which the dispersion relation takes the
form 
\begin{equation}
E^2=p^2c^2+m_g^2c^4\,,
\end{equation}
with $E$ and $p$ the energy and momentum of the graviton, respectively, $m_g$
its mass, and $c$ the speed of light.  In this case, different frequency
components in a GW signal propagate at different group velocities and accumulate
a frequency-dependent phase shift before reaching the
detector~\cite{Will:1997bb,Mirshekari:2011yq},
\begin{equation}
\delta\Psi_{m_g}(f)
=
-\frac{m_g^2}{f}\frac{\pi  c^4}{h^2  H_0}
\int_0^z
\frac{(1+z')^{-2}}
{\sqrt{\Omega_m(1+z')^3+\Omega_\Lambda}}
\rmd z'\,,
\end{equation}
where $h$ is the Planck constant, $z$ is the source redshift, $H_0$ is the
Hubble constant, and $\Omega_m$ and $\Omega_\Lambda$ are the matter and
dark-energy density parameters, respectively. Here we adopt the Planck 2015
cosmological parameters~\cite{Ade:2015xua}.

In this subsection for the massive-graviton tests, we keep the binary
configuration, detector network, common inference parameters, and zero-noise
setup of Sec.~\ref{subsec:PN test}, and replace $\delta\hat{\varphi}_0$ by the
graviton mass $m_g$. We consider injections with $m_g=0,1,\ldots,5$ in the unit
of $10^{-23}\,{\mathrm{eV}}/c^2$, all at $\rho_{\mathrm{inj}}=100$. The GR model
$M_{\mathrm{I}}$ fixes $m_g=0$, while the massive-graviton model
$M_{\mathrm{II}}$ additionally varies $m_g\geq0$. Unlike the 0PN deviation
considered above, the GR value lies at a one-sided boundary, and the leading
waveform modification is quadratic in the physical parameter $m_g$. We consider
both uniform and log-uniform priors for $m_g$. For the uniform family,
$m_g\sim{\cal U}(0,m_g^{\mathrm{w}})$, we vary the upper bound
$m_g^{\mathrm{w}}$ from $10$ to $10^3$. For the log-uniform family,
$\pi(m_g)\propto 1/m_g$ between an upper bound $m_g^{\mathrm{u}}$ and a lower
bound $m_g^{\mathrm{l}}$, we separately vary $m_g^{\mathrm{u}}$ from $10$ to
$10^3$ while fixing $m_g^{\mathrm{l}}=10^{-1}$, and vary $m_g^{\mathrm{l}}$ from
$10^{-3}$ to $10^{-1}$ while fixing $m_g^{\mathrm{u}}=10$.  All prior bounds are
given in the unit of $10^{-23}\,{\mathrm{eV}}/c^2$. As in the preceding
analysis, we use $b=1\%$, corresponding to $\rho_{\mathrm{train}}=10$.

Figure~\ref{fig:mg prior} compares the resulting BFs, FBFs, and posteriors.  For
the uniform priors, the $m_g$ posteriors are nearly unchanged as the upper bound
is varied, whereas the ordinary BF shifts by two orders of magnitude across the
tested prior ranges. Similarly to the 0PN deviation case, here we highlight the
$m_g=4\times 10^{-23}\,{\mathrm{eV}}/c^2$ injection, where the BF decreases from
about $10$ to $0.1$ and reverses the model preference as the prior width
increases from $10$ to $10^3$. We again find that the FBF strongly reduces the
$2\,{\mathrm{dex}}$ prior-width variation to less than about
$0.2\,{\mathrm{dex}}$ across different injections. For the highlighted
$m_g=4\times 10^{-23}\,{\mathrm{eV}}/c^2$ injection, the spread is reduced from
$1.995\,{\mathrm{dex}}$ for the BF to $0.061\,{\mathrm{dex}}$ for the FBF. The
preference progression with injected $m_g$ is retained.

A different behavior is seen for the log-uniform priors. As the upper bound is
varied, the posteriors remain nearly unchanged, and the BF already changes only
modestly. The corresponding FBF remains close to it while showing a somewhat
smaller spread. For the highlighted $m_g=4\times 10^{-23}\,{\mathrm{eV}}/c^2$
injection, the spreads are $0.26\,{\mathrm{dex}}$ and $0.12\,{\mathrm{dex}}$ for
the BF and FBF, respectively.  When the lower bound is varied, the posterior
itself also changes slightly; for the same injection, the BF and FBF spreads are
$0.28\,{\mathrm{dex}}$ and $0.19\,{\mathrm{dex}}$, respectively. The uniform and
log-uniform upper-bound scans are deliberately performed over the same set of
upper bounds, allowing a direct comparison of the two prior measures under
otherwise matched prior-range variations. Notably, for the $m_g=4\times
10^{-23}\,{\mathrm{eV}}/c^2$ injection, the mean values of the FBFs over these
five upper bounds differ by only $0.16\,{\mathrm{dex}}$ between the uniform and
log-uniform prior families, indicating a degree of reduced prior-shape
dependence of the FBF. The massive-graviton case is structurally different from
the 0PN study: $m_g$ enters the waveform through $m_g^2$, while the GR value
$m_g=0$ lies at the boundary of the physical parameter space. The corresponding
asymptotic behavior is discussed in the next section.

\section{Asymptotic Structure and Training-Fraction Scaling}
\label{sec:asymptotic}

In the examples of Sec.~\ref{sec:applications}, we fixed the injected network
SNR at $\rho_{\mathrm{inj}}=100$, so that each training fraction corresponds to
a specific training SNR. We found that a training fraction of $b=1\%$ already
provides sufficient prior training in these examples. For signals with different
SNRs, one may in principle perform an individual scan over $b$ for each signal,
but it is also useful to seek a more general prescription for choosing $b$
across different SNRs. \citet{OHagan:1995FBF} discussed the analogous
large-sample problem in terms of the sample size $n$. Here we formulate the
corresponding question for GW inference in the high-SNR limit and study the
scaling of $b$ with $\rho$, with the aim of retaining effective model
discrimination while reducing prior sensitivity through fractional training.

Before turning to the asymptotic expressions, we introduce the notation used in
this section. The waveform under $M_{\mathrm{I}}$ is written as $\bm h(\bmt)$
and is nested within $\bm H(\bmxi)$ under $M_{\mathrm{II}}$, with
$\bmxi=\{\bmt,\lambda\}$. We choose the parameterization such that the nested
point is at $\lambda=0$,
\begin{equation}
    \bm H(\bmt,\lambda=0)=\bm h(\bmt)\,.
\end{equation}
The extra waveform contribution $\delta\bm h(\bmt,\lambda):=\bm
H(\bmt,\lambda)-\bm h(\bmt)$ is assumed to be a small correction to the leading
waveform, $\delta\bm h\sim\epsilon\bm h$ with $\epsilon\ll1$, with the
additional parameter chosen such that $\lambda={\cal O}(\epsilon)$. We denote
the likelihoods under the two models by $L_{\mathrm{I}}(\bmt)\equiv L(\bm
d|\bmt,M_{\mathrm{I}})$ and $L_{\mathrm{II}}(\bmxi)\equiv L(\bm
d|\bmxi,M_{\mathrm{II}})$.  Maximum-likelihood quantities are marked by hats,
for example, $\hat{\bmt}_{\mathrm{I}} := \operatorname*{argmax}_{\bmt}
L_{\mathrm{I}} (\bmt)$ and $\hat{\bmxi}_{\mathrm{II}} :=
\operatorname*{argmax}_{\bmxi} L_{\mathrm{II}}(\bmxi)
=\{\hat{\bmt}_{\mathrm{II}}, \hat\lambda_{\mathrm{II}}\}$, with corresponding
maximum likelihoods $\hat L_{\mathrm{I}}$ and $\hat L_{\mathrm{II}}$. We focus
below in the main text on the leading behavior in the regular high-$\rho$ and
small-$\epsilon$ regime; the higher-order terms and their explicit order
counting are derived in Appendix~\ref{app:asymptotic derivations}.

\subsection{Asymptotic Behavior of the Bayes Factor}
\label{subsec:bf asymptotic}

Here we adopt the standard Laplace asymptotic expansion to calculate the
asymptotic behavior of the evidences and the BF.  At high SNR, the likelihoods
are sharply localized around their maxima. Their local curvatures are given at
leading order by the Fisher information matrices
\begin{equation}
    F^{\mathrm{I}}_{\alpha\beta}:=
    \bigl({\bm h}_{,\alpha},{\bm h}_{,\beta}\bigr)\,,
    \qquad
    F^{\mathrm{II}}_{\mu\nu}:=
    \bigl({\bm H}_{,\mu},{\bm H}_{,\nu}\bigr)\,,
\end{equation}
where the derivatives are evaluated at the injected parameters. Evaluating at
the maximum-likelihood points gives relative corrections of order ${\cal
O}(\epsilon)+ {\cal O}(\rho^{-1})$. Next, we extract the $\rho$ dependence
explicitly, defining 
\begin{equation}
\bar F^{\mathrm{I}}_{\alpha\beta}:=\rho^{-2}F^{\mathrm{I}}_{\alpha\beta}\,,
\qquad
\bar F^{\mathrm{II}}_{\mu\nu}:=\rho^{-2}F^{\mathrm{II}}_{\mu\nu}\,.
\end{equation}
The local likelihoods are therefore written at leading order as
\begin{equation}
    \begin{aligned}
    -\ln L_{\mathrm{I}}(\bmt)
    &\simeq
    -\ln\hat L_{\mathrm{I}}
    +\frac{\rho^2}{2}\,
    \bar F^{\mathrm{I}}_{\alpha\beta}
    \Delta\theta_{\mathrm{I}}^{\alpha}
    \Delta\theta_{\mathrm{I}}^{\beta}\,,
    \\
    -\ln L_{\mathrm{II}}(\bmxi)
    &\simeq
    -\ln\hat L_{\mathrm{II}}
    +\frac{\rho^2}{2}\,
    \bar F^{\mathrm{II}}_{\mu\nu}
    \Delta\xi^{\mu}\Delta\xi^{\nu}\,,
\end{aligned}
\end{equation}
where $\Delta\bmt_{\mathrm{I}}:=\bmt-\hat{\bmt}_{\mathrm{I}}$ and
$\Delta\bmxi:=\bmxi-\hat{\bmxi}_{\mathrm{II}}$.  The evidence integrals are
dominated by these leading Gaussian terms, yielding
\begin{align}
    Z_{\mathrm{I}}
    &=
    \hat\pi_{\mathrm{I}}\hat L_{\mathrm{I}}
    (2\pi)^{p_{\mathrm{I}}/2}
    \rho^{-p_{\mathrm{I}}}
    |\bar{F}^{\mathrm{I}}|^{-1/2}
    \left[1+{\cal O}(\epsilon)+{\cal O}(\rho^{-1})\right]\,,
    \notag
    \\[2mm]
    Z_{\mathrm{II}}
    &=
    \hat\pi_{\mathrm{II}}\hat L_{\mathrm{II}}
    (2\pi)^{p_{\mathrm{II}}/2}
    \rho^{-p_{\mathrm{II}}}
    |\bar{F}^{\mathrm{II}}|^{-1/2}
    \left[1+{\cal O}(\rho^{-1})\right]\,,
    \label{eq:evidence asym}
\end{align}
where $p_{\mathrm{I}}$ and $p_{\mathrm{II}}$ are the parameter dimensions of the
two models, and $\hat\pi_{\mathrm{I}}$ and $\hat\pi_{\mathrm{II}}$ denote the
prior densities evaluated at the corresponding maximum-likelihood points. The
${\cal O}(\epsilon)$ term vanishes when $M_{\mathrm{I}}$ is true. 

Taking the ratio of the two expressions in Eq.~\eqref{eq:evidence asym}, we
obtain 
\begin{equation}
    \begin{aligned}
        2\ln B ={}&
        2\ln l
        -2\Delta p\ln\rho
        \\
        &+
        2\ln\frac{\hat\pi_{\mathrm{II}}}{\hat\pi_{\mathrm{I}}}
        +\Delta p\ln(2\pi)
        +\ln\frac{|\bar{F}^{\mathrm{I}}|}{|\bar{F}^{\mathrm{II}}|}
        \\
        &+
        {\cal O}(\epsilon)+ {\cal O}(\rho^{-1})\,,
    \end{aligned}
    \label{eq:bf asymptotic}
\end{equation}
where $l=\hat L_{\mathrm{II}}/{\hat L_{\mathrm{I}}}$ is the LR, and $\Delta
p=p_{\mathrm{II}}-p_{\mathrm{I}}$ is the number of additional parameters in the
extended model $M_{\mathrm{II}}$.  In the first line of Eq.~(\ref{eq:bf
asymptotic}), the term $2\ln l$ is the improvement in the maximum likelihood,
whereas $-2\Delta p\ln\rho$ is the asymptotic Occam penalty. The second line
contains the local prior-density and curvature contributions which are ${\cal
O}(1)$.

The BF is asymptotically consistent under either
model~\cite{Schwarz:1978BIC,Kass:1995loi}.  When $M_{\mathrm{I}}$ is true, both
models contain the true waveform and the additional parameter in
$M_{\mathrm{II}}$ only improves the fit through statistical fluctuations, giving
$2\ln l={\cal O}(1)$.  When $M_{\mathrm{II}}$ is true with a fixed small
deviation, refitting the common parameters in $M_{\mathrm{I}}$ generally leaves
a residual waveform contribution of order ${\cal O}(\epsilon\rho)$. The
corresponding likelihood loss therefore scales as $2\ln l = {\cal
O}(\epsilon^2\rho^2)$.  The explicit order counting is given in
Appendix~\ref{app:likelihood ratio posterior}. Substituting these results into
Eq.~\eqref{eq:bf asymptotic} gives
\begin{equation}
    2\ln B=
    \begin{cases}
        -2\Delta p\ln\rho+{\cal O}(1)
        \,,
        & M_{\mathrm{I}}\ {\mathrm{true}}\,,
        \\[2mm]
        {\cal O}(\epsilon^2\rho^2)\,,
        & M_{\mathrm{II}}\ {\mathrm{true}}\,.
    \end{cases}
    \label{eq:bf two sided scaling}
\end{equation}
When $M_{\mathrm{I}}$ is true, $\ln B$ accumulates support for the simpler model
due to the Occam penalty, and tends to $-\infty$ as $\rho\to\infty$. When
$M_{\mathrm{II}}$ is true, the positive likelihood-ratio contribution grows as
${\cal O}(\epsilon^2\rho^2)$ and dominates the logarithmic complexity penalty,
and $\ln B$ tends to $+\infty$ as $\rho\to\infty$. Retaining only the leading
SNR-dependent terms in Eq.~\eqref{eq:bf asymptotic} gives the approximation
\begin{equation}
    2\ln B_{\mathrm{BIC}}:= 2\ln l - 2\Delta p\ln\rho\,.
    \label{eq:BIC approximation}
\end{equation}
This has the same form as the Schwarz criterion~\cite{Schwarz:1978BIC}, or
Bayesian information criterion (BIC), with $\rho^2$ playing the role of the
sample size $n$ in the GW context.  For GR injections in the massive-graviton
test, the leading waveform correction is proportional to $m_g^2$, and we instead
use $2\ln B_{\mathrm{BIC}}=2\ln l-\ln\rho$, as derived in
Appendix~\ref{app:massive graviton asymptotics}.

\subsection{Consistency Requirements for the Fractional Bayes Factor}
\label{subsec:fbf asymptotic}

Figure~\ref{fig:dchi0 training fraction choice} has illustrated the basic
trade-off in choosing the training fraction. The training likelihood should
contain sufficient information to reduce prior sensitivity, while as much of the
data as possible should be retained for model comparison.  In the high-SNR
regime, we expect the absolute amount of training information to remain
sufficiently large, and possibly to continue growing as $\rho$ increases, while
the fraction of information used for training should vanish in this limit.
Similar to the large-sample argument of \citet{OHagan:1995FBF}, the intuition
$b\to0$ can also be recovered by requiring the FBF to retain asymptotic
model-selection consistency.
 
The same Laplace expansion used above can be applied to the normalization
constants $Z_{\mathrm{I}}(b)$ and $Z_{\mathrm{II}}(b)$ entering the FBF, since
raising the likelihood to the power $b$ does not change its maximum, as $
\partial_\alpha \ln L^b = b\,\partial_\alpha \ln L$. The quadratic term in the
local log-likelihood is therefore multiplied by $b$, corresponding to an
effective information scale of $b\rho^2$. Assuming the training SNR
$\rho_{\mathrm{train}}=\sqrt{b}\,\rho$ is sufficiently large, both the full and
powered likelihoods are sufficiently localized, and the fractional evidences
have the asymptotic forms
\begin{align}
    Z_{\mathrm{I}}^{\mathrm{F}}(b)
    &=
    \hat L_{\mathrm{I}}^{\,1-b}b^{p_{\mathrm{I}}/2}
    \left[
        1+ {\cal O}(\epsilon)+{\cal O}(\rho^{-1})
        +{\cal O}(\rho_{\mathrm{train}}^{-1})
    \right]\,,\notag
    \\[2mm]
    Z_{\mathrm{II}}^{\mathrm{F}}(b)
    &=
    \hat L_{\mathrm{II}}^{\,1-b}b^{p_{\mathrm{II}}/2}
    \left[
        1+{\cal O}(\rho^{-1})
        +{\cal O}(\rho_{\mathrm{train}}^{-1})
    \right]\,.
    \label{eq:fbf evidence asymptotic}
\end{align}
The ordinary and fractional evidence expansions used here are derived in
Appendix~\ref{app:laplace expansions draft}. Taking the ratio gives the
following asymptotic form for the FBF,
\begin{equation}
    \begin{aligned}
            2\ln B^{\mathrm{F}}(b)
    ={}&
    2(1-b)\ln l
    +\Delta p\ln b\\
    &
    +{\cal O}(\epsilon)
    +{\cal O}(\rho^{-1})
    +{\cal O}(\rho_{\mathrm{train}}^{-1})\,.
    \end{aligned}
    \label{eq:fbf asymptotic}
\end{equation}

Comparing Eq.~\eqref{eq:fbf asymptotic} with Eq.~\eqref{eq:bf asymptotic}, the
explicit ${\cal O}(1)$ terms in the second line of Eq.~\eqref{eq:bf
asymptotic}---including the local prior-density term, the likelihood-curvature
determinants, and the factors of $2\pi$---cancel at the leading Laplace order
between the full and powered contributions. In the first line, the LR
contribution is reduced by the $b$ fraction of information used for training,
while the remaining explicit dependence on the training fraction appears through
the logarithmic term $\Delta p\ln b<0$. This leading-order expression also
qualitatively explains the two features observed at a finite SNR in
Sec.~\ref{sec:applications}. With fixed data, the competition between the
decreasing LR term and the less negative $\Delta p\ln b$ term explains the
non-monotonic dependence on $b$ in Fig.~\ref{fig:dchi0 training fraction
choice}; at a fixed $b$, the monotonic dependence on $\ln l$ explains the
broadly preserved LR ordering in Fig.~\ref{fig:noise lr bf fbf}.  Within the
same Laplace approximation, the LR can also be related to the
posterior-deviation diagnostic used in Sec.~\ref{subsec:PN test}.  For one
additional parameter,
\begin{equation}
    2\ln l
    \simeq
    \frac{\hat\lambda_{\mathrm{II}}^2}{\sigma_\lambda^2}\,,
    \qquad
    2\ln B^{\mathrm{F}}(b)
    \simeq
    (1-b)\frac{\hat\lambda_{\mathrm{II}}^2}{\sigma_\lambda^2}
    +\ln b\,,
    \label{eq:posterior deviation asymptotic}
\end{equation}
where $\sigma_\lambda$ denotes the marginal posterior uncertainty of $\lambda$
under $M_{\mathrm{II}}$. The detailed derivation is given in
Appendix~\ref{app:likelihood ratio posterior}. This relation explains why the
posterior deviation, the LR, and the FBF follow the same leading progression as
a nonzero deviation becomes increasingly resolved.

We next consider the consistency requirements for $b$ as $\rho$ increases.  When
$M_{\mathrm{I}}$ is true, the LR contribution remains ${\cal O}(1)$, and
Eq.~\eqref{eq:fbf asymptotic} reduces to
\begin{equation}
    2\ln B^{\mathrm{F}}(b)
    =
    \Delta p\ln b+ {\cal O}(1)\,.
    \label{eq:fbf null scaling}
\end{equation}
For the FBF to accumulate increasing support for the simpler model, as does the
BF, the training fraction must therefore tend to zero as $\rho$ increases. In
this sense, the training-fraction term plays a role analogous to the Occam
penalty in the ordinary BF. When $M_{\mathrm{II}}$ is true, $2\ln
l={\cal O}(\epsilon^2\rho^2)$ and the factor $1-b$ approaches unity as $b\to0$.
Together with the assumed training condition that $\rho_{\mathrm{train}}$
remains sufficiently large, the logarithmic term $\Delta p\ln b$ remains
subleading to the ${\cal O}(\epsilon^2\rho^2)$ LR growth. The FBF therefore
preserves consistency on the $M_{\mathrm{II}}$ side as well.

We therefore obtain that the training fraction must vanish in the high-SNR limit
from the consistency requirement. This condition must be imposed together with
the training requirement used throughout the expansion, that
$\rho_{\mathrm{train}}=\sqrt{b}\,\rho$ remains sufficiently large. The following
subsection considers SNR-dependent choices of $b$ that satisfy both
requirements.

\subsection{SNR-dependent Training-fraction Scaling}
\label{subsec:training fraction scaling}

We first consider a simple power-law scaling for the training fraction under the
two requirements (i) $b\to0$ and (ii) $\rho_{\mathrm{train}}\gg 1$ as
$\rho\to\infty$,
\begin{equation}
    b=\left(\frac{\rho_{\mathrm{th}}}{\rho}\right)^s\,,
    \qquad
    0<s\leq2\,,
    \label{eq:power law training}
\end{equation}
where $\rho_{\mathrm{th}}$ sets the characteristic training strength. The
corresponding training SNR is
\begin{equation}
    \rho_{\mathrm{train}}
    =
    \sqrt{b}\,\rho
    =
    \rho_{\mathrm{th}}^{s/2}\rho^{1-s/2}\,.
\end{equation}
Thus, $s>0$ guarantees that the fraction used for training decreases as $\rho$
increases, while $s\leq2$ ensures that $\rho_{\mathrm{train}}$ does not decrease
with $\rho$.  Substituting Eq.~\eqref{eq:power law training} into
Eq.~\eqref{eq:fbf asymptotic}, the leading behavior is
\begin{equation}
    2\ln B^{\mathrm{F}}
    =
    \begin{cases}
        -s\Delta p\ln\rho+{\cal O}(1)
        \,,
        & M_{\mathrm{I}}\ {\mathrm{true}}\,,
        \\[2mm]
        {\cal O}(\epsilon^2\rho^2)
        \,,
        & M_{\mathrm{II}}\ {\mathrm{true}}\,.
    \end{cases}
    \label{eq:power law fbf scaling}
\end{equation}
When $M_{\mathrm{I}}$ is true, the parameter $s$ therefore controls the
logarithmic rate at which the FBF accumulates support for the simpler model,
with a larger $s$ giving a faster rate. When $M_{\mathrm{II}}$ is true, the
training correction scales as ${\cal O}(\epsilon^2\rho^{2-s})$ and is subleading
to the ${\cal O}(\epsilon^2\rho^2)$ LR contribution for any $s>0$.

In the power-law family, we first consider the boundary case $s=2$.  Then the
training SNR is fixed at $\rho_{\mathrm{train}}=\rho_{\mathrm{th}}$, while under
$M_{\mathrm{I}}$ the FBF retains the same leading logarithmic behavior as the
ordinary BF and the BIC-like approximation. This choice therefore provides a
simple fixed-training-SNR reference.  A smaller value of $s$ assigns
progressively more information to the training as the total SNR increases.
Following the square-root choice considered by \citet{OHagan:1995FBF}, we take
$s=1$ as a representative robustness-oriented power-law prescription. In this
case, $\rho_{\mathrm{train}}=\sqrt{\rho_{\mathrm{th}}\rho}$ grows as
$\rho^{1/2}$, while the training fraction still vanishes and hence satisfies the
consistency requirement. In this work, we take $\rho_{\mathrm{th}}=8$, as a
conventional SNR benchmark widely used in the GW sensitivity and detection
forecasts~\cite{KAGRA:2013rdx}.  The two reference power-law prescriptions are
therefore
\begin{align}
    s=2:\qquad
    b&=\frac{64}{\rho^2}\,,
    \qquad
    \rho_{\mathrm{train}}=8\,,
    \label{eq:fixed training choice}
    \\
    s=1:\qquad
    b&=\frac{8}{\rho}\,,
    \qquad
    \rho_{\mathrm{train}}=\sqrt{8\rho}\,.
    \label{eq:sqrt training choice}
\end{align}

The $s=2$ choice is also useful as a starting point for a slowly increasing
training strength with the SNR.  A natural modification is to add a logarithmic
factor to the numerator, giving
\begin{equation}
    b=\frac{\kappa\ln\rho}{\rho^2}\,,
    \qquad
    \kappa>0\,.
    \label{eq:logarithmic training}
\end{equation}
A logarithmically growing training sample size was also considered by
\citet{OHagan:1995FBF} in the i.i.d.\ setting.
The corresponding training SNR is
\begin{equation}
    \rho_{\mathrm{train}}=\sqrt{\kappa\ln\rho}\,,
\end{equation}
which increases only slowly as $\sqrt{\ln\rho}$.  Substituting
Eq.~\eqref{eq:logarithmic training} into Eq.~\eqref{eq:fbf asymptotic}, the
leading behavior is
\begin{equation}
    2\ln B^{\mathrm{F}}
    =
    \begin{cases}
        -2\Delta p\ln\rho
        + {\cal O}(\ln\ln\rho)\,,
        & M_{\mathrm{I}}\ {\mathrm{true}}\,,
        \\[2mm]
        {\cal O}(\epsilon^2\rho^2)\,,
        & M_{\mathrm{II}}\ {\mathrm{true}}\,.
    \end{cases}
    \label{eq:logarithmic fbf scaling}
\end{equation}
Under $M_{\mathrm{I}}$, the logarithmic prescription therefore retains the same
leading $-2\Delta p\ln\rho$ behavior as in the $s=2$ case, with only a
subleading correction proportional to $\ln\ln\rho$. Under $M_{\mathrm{II}}$, the
training subtraction is ${\cal O}(\epsilon^2\ln\rho)$ and remains subleading to
the ${\cal O}(\epsilon^2\rho^2)$ LR growth. The logarithmic prescription thus
combines a slowly increasing training strength with the same leading asymptotic
behavior as in the fixed-training $s=2$ choice. For the numerical studies below,
we take $\kappa=24$, with the three SNR-dependent prescriptions listed in
Table~\ref{tab:effective training snr}. At $\rho=100$, the logarithmic and $s=1$
choices give $\rho_{\mathrm{train}}=10.5$ and $28.3$, respectively, 
corresponding to the training strengths of the $b=1\%$ and $b=8\%$ cases in
Sec.~\ref{sec:applications}, for which $\rho_{\mathrm{train}}=10$ and $28.3$.

\begin{table}[t]
\centering
\setlength{\tabcolsep}{10pt}
\renewcommand{\arraystretch}{1.2}
\caption{Effective training SNR for the three training-fraction
prescriptions considered in this work.}
\label{tab:effective training snr}
\begin{tabular}{@{}rccc@{}}
\hline\hline
\rule{0pt}{3ex}
& \multicolumn{3}{c}{
$\rho_{\mathrm{train}}=\sqrt{b}\,\rho$} \\[3pt]
\cline{2-4}
\rule{0pt}{3ex}
$\rho$
& $b=64/\rho^2$
& $b=8/\rho$
& $b=(24\ln\rho)/\rho^2$ \\[3pt]
\hline
10   & 8.0 & 8.9  & 7.4  \\
20   & 8.0 & 12.6 & 8.5  \\
30   & 8.0 & 15.5 & 9.0  \\
50   & 8.0 & 20.0 & 9.7  \\
100  & 8.0 & 28.3 & 10.5 \\
200  & 8.0 & 40.0 & 11.3 \\
300  & 8.0 & 49.0 & 11.7 \\
500  & 8.0 & 63.2 & 12.2 \\
1000 & 8.0 & 89.4 & 12.9 \\
\hline\hline
\end{tabular}
\end{table}

\begin{figure*}[t]
\centering
\begin{minipage}[t]{0.49\textwidth}
\centering
\includegraphics[width=\linewidth]{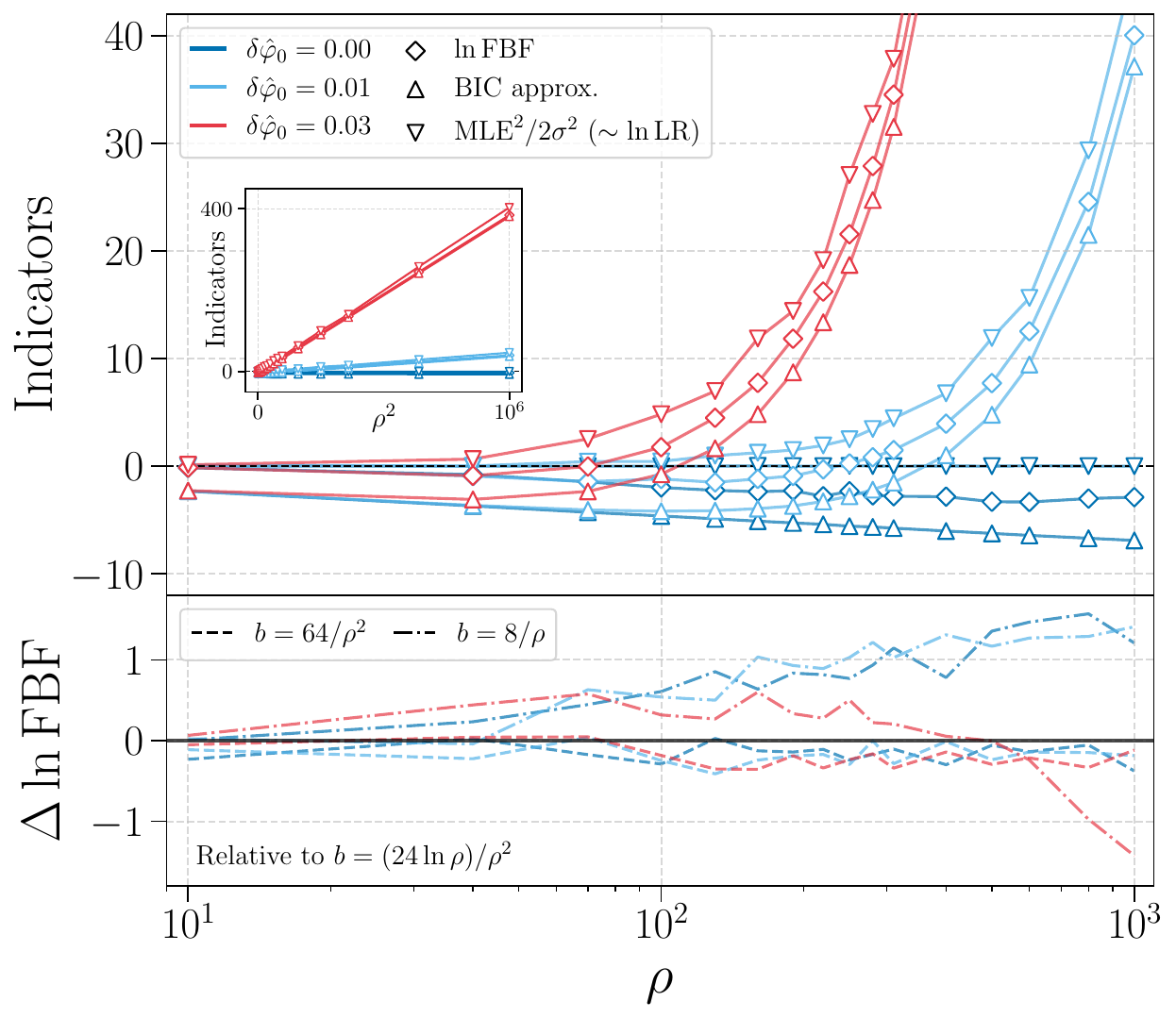}\\[-2pt]
(a) 0PN deviation
\end{minipage}\hfill
\begin{minipage}[t]{0.49\textwidth}
\centering
\includegraphics[width=\linewidth]{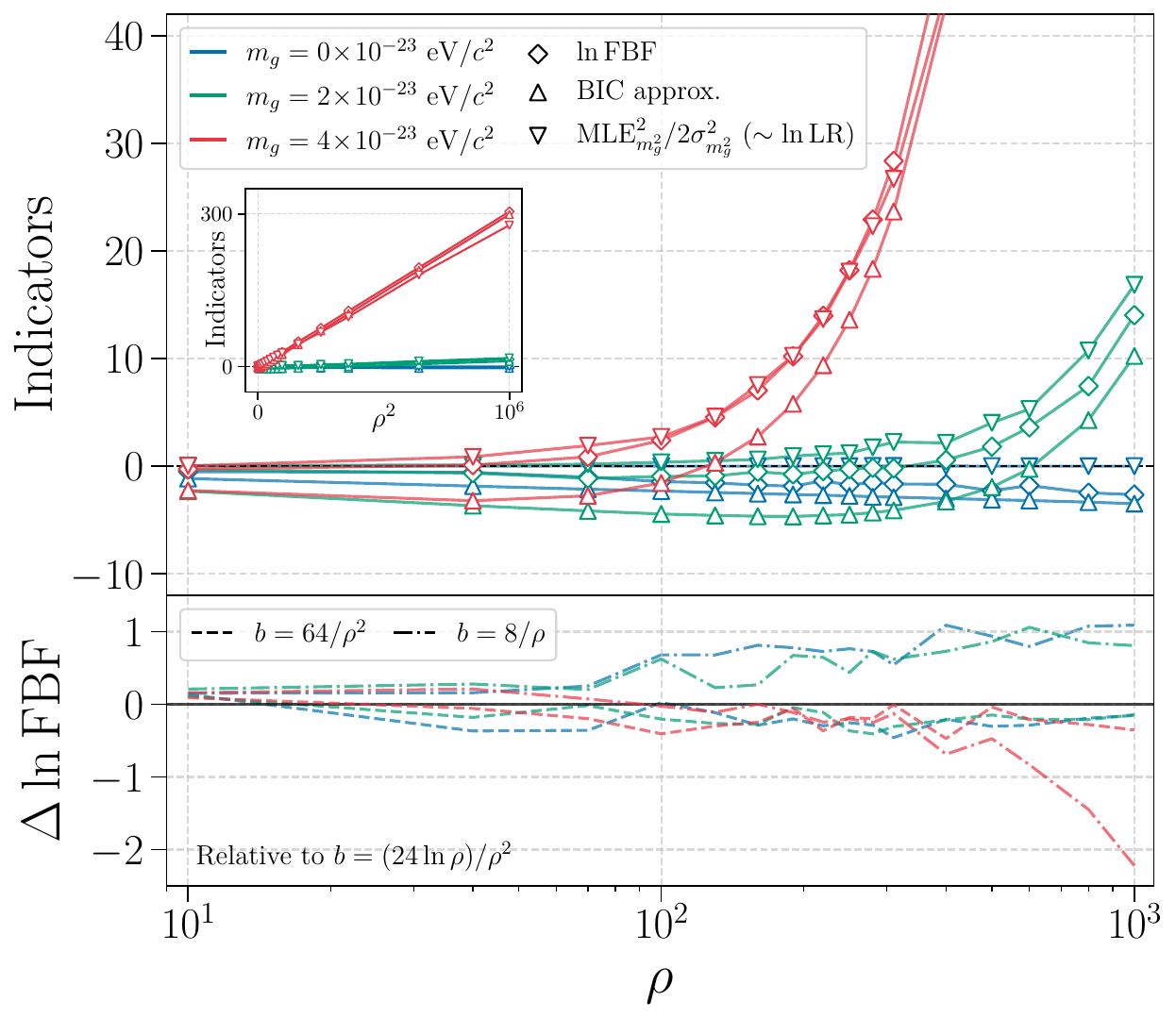}\\[-2pt]
(b) Massive graviton
\end{minipage}
\caption{Asymptotic behavior of  the model-comparisons and the
posterior-deviation indicators for the 0PN and massive-graviton tests. In the
upper panels, the FBF is evaluated with the logarithmic prescription
$b=24\ln\rho/\rho^2$ and compared with the BIC approximation in
Eq.~\eqref{eq:BIC approximation} and the posterior-deviation indicator
$\hat\lambda_{\mathrm{II}}^2/(2\sigma_\lambda^2)$. The insets show the same
quantities against $\rho^2$. The lower panels show the differences in $\ln
B^{\mathrm{F}}$ obtained by subtracting the logarithmic result from the results
for the two power-law scalings: $b=64/\rho^2$ and $b=8/\rho$.  Colors denote the
injected deviations shown in the legends. In panel (b), the posterior-deviation
indicator is evaluated in $m_g^2$.}
\label{fig:asymptotic comparison}
\end{figure*}

Figure~\ref{fig:asymptotic comparison} compares the posterior-deviation
indicator, the BIC-like approximation, and the FBF for zero-noise 0PN and
massive-graviton injections over $10\leq\rho\leq1000$.  We adopt uniform priors
on $\delta\hat{\varphi}_0\in[-1,1]$ and
$m_g\in[0,100]\times10^{-23}\,\mathrm{eV}/c^2$, respectively.  The SNR is varied
by rescaling the noise-weighted inner product while keeping the injected
waveform and propagation distance fixed. In the upper panels, the FBF is
evaluated with the logarithmic prescription $b=(24\ln\rho)/\rho^2$. The
posterior indicator $\hat\lambda_{\mathrm{II}}^2/(2\sigma_\lambda^2)$ measures
the departure from the GR value $\lambda=0$ and approximates $\ln l$ in the
local quadratic regime, as in Eq.~\eqref{eq:posterior deviation asymptotic}. For
the massive-graviton test, the leading waveform correction is proportional to
$m_g^2$, so we use $\lambda=m_g^2$ to express this correction linearly in
$\lambda$.  The corresponding local expansion, including the distinct structure
at $m_g=0$, is given in Appendix~\ref{app:massive graviton asymptotics}.  For
the GR injections, the two models have the same theoretical maximum likelihood,
so the posterior indicator shows no systematic growth, while the FBF and the
BIC-like approximation increasingly favor $M_{\mathrm{I}}$.  For the nonzero
injections, all three indicators rise together once the deviation is resolved,
with larger injected deviations producing faster growth. The insets show their
common leading ${\cal O}(\rho^2)$ behavior, consistent with the preceding
analysis.

The lower panels compare the two power-law prescriptions with the logarithmic
choice. Despite their different training strengths, they produce only
order-unity differences in $\ln B^{\mathrm{F}}$ over the considered SNR range.
Given this practical agreement, we recommend using the logarithmic scaling
$b=24\ln\rho/\rho^2$: it allows the training information to grow slowly with SNR
while retaining the same leading null-side asymptotic behavior as the BF.

\section{Discussion and Conclusions}
\label{sec:conclusions}

Bayesian model comparison has been widely used in GW data analysis, with the BF
quantifying the relative support that the data provide for competing
models~\cite{Veitch:2009hd,Agathos:2013upa,Thrane:2018qnx}.  When the prior
information on additional physical effects or deviation parameters is limited,
the BF can depend strongly on the adopted prior specification, resulting in
orders-of-magnitude variations and possibly different model preferences, even
when different priors yield nearly identical posteriors in parameter estimation.
This issue has been recognized in the GW literature, for example, in
parametrized tests of GR, ringdown mode searches, and eccentricity
analyses~\cite{LIGOScientific:2026fcf, LIGOScientific:2021sio,
Isi:2022cii,Gupte:2024jfe}.  In this work, we present the first application of
the novel FBF~\cite{OHagan:1995FBF} to GW data analysis to address this
sensitivity under weak prior information. By using a fraction of the likelihood
information to train the priors and the remainder for model comparison, the FBF
substantially reduces the influence of weakly specified prior ranges.  We find
that training at an effective SNR near the detection threshold is already
sufficient to strongly suppress the variation across priors whose widths differ
by orders of magnitude.

We used controlled injections, testing GR against a model allowing a 0PN phase
deviation to examine the effects of the prior range and fractional training on
the model comparison.  As shown in Fig.~\ref{fig:dchi0 zn 001}, the FBF at
$b=1\%$ reduces the roughly $2\,\mathrm{dex}$ prior-width variation of the BF to
about $0.1$--$0.3\,\mathrm{dex}$, while retaining the overall progression of
model preference with the injected deviation parameter.  Figure~\ref{fig:noise
lr bf fbf} compares the FBF, BF, and LR across 200 paired Gaussian-noise
realizations. The FBF reduces prior dependence while retaining noise-induced
fluctuations that broadly follow the LR ordering.  The AUCs of the FBF, BF, and
LR differ by only about $1\%$.  We also considered testing GR against the
massive-graviton model, in which $m_g$ enters the propagation phase
quadratically and GR lies at the boundary of the physical domain $m_g\geq0$. 
With a uniform prior on the physical mass, we find a similar reduction of
prior-width sensitivity to that in the 0PN study.  For log-uniform priors,
varying either prior bound by two orders of magnitude produces only modest
changes in the ordinary BF. The FBF gives similar values with a somewhat smaller
spread in the upper-bound scan, as shown in Fig.~\ref{fig:mg prior}.

We also investigated how the choice of the training fraction $b$ affects these
GW model comparisons. Using the effective SNR $\rho_{\mathrm{train}}=\sqrt
b\,\rho$ to characterize the training strength, we find from our numerical scans
that a small training fraction already substantially reduces the prior-range
sensitivity for the signals and prior families considered here, while moderate
increases in the training produce relatively small changes in the FBF, as shown
in Fig.~\ref{fig:dchi0 training fraction choice}.  The variation across prior
ranges can be strongly reduced even when the training likelihood remains
affected by the prior boundaries, as illustrated in the Gaussian example in
Appendix~\ref{app:partial training}.  As discussed in Sec.~\ref{subsec:FBF}, $b$
controls the allocation of the likelihood information without encoding
additional prior knowledge.  On the prudent side, scanning $b$ and reporting the
full FBF path certainly make both the residual prior dependence and the effect
of further training explicit.

We derived the high-SNR asymptotic behavior of the BF and FBF in
Sec.~\ref{sec:asymptotic} and Appendix~\ref{app:asymptotic derivations}.  This
analysis identifies conditions for appropriate FBF behavior in the
information-rich regime and guides the choice of $b$ at different SNRs.  As in
the i.i.d.\ analysis of \citet{OHagan:1995FBF}, we find that asymptotic
consistency requires $b\to0$ as $\rho\to\infty$, so that training uses a
vanishing fraction of the total information. To further reduce prior
sensitivity, we also seek a training SNR that increases with $\rho$. We
recommend to use the logarithmic prescription $b=24\ln\rho/\rho^2$, which allows
the training SNR to grow slowly while retaining the leading SNR scaling of the
ordinary BF under either hypothesis. Over $10\leq\rho\leq1000$, this
prescription gives a training SNR of approximately $7.4$--$12.9$, close to the
detection threshold.  We also examined the power-law family
$b=(\rho_{\mathrm{th}}/\rho)^s$, taking $s=1$ and $s=2$ as representative
choices, which give increasing and fixed training SNRs, respectively. As shown
in Fig.~\ref{fig:asymptotic comparison}, these three prescriptions yield only
order-unity differences in the logarithmic FBF over this SNR range in the
zero-noise 0PN and massive-graviton tests, despite their different training
strengths. It further shows the robustness of FBFs.

Our results show that the FBF can serve as
a robust tool for testing GR with GW data by substantially reducing sensitivity
to prior ranges.  In future work, FBFs are expected to be useful in a variety of
other GW applications, including searches for additional
polarizations~\cite{Wong:2021cmp} and post-merger
echoes~\cite{LIGOScientific:2021sio}, as well as additional ringdown
modes~\cite{Isi:2019aib}. The latter also present a nontrivial extension of the
present analysis: when the amplitude of an additional mode vanishes, its phase
becomes unidentifiable.  Population analyses offer further applications in
identifying additional peaks or subpopulations in the compact-binary mass
distribution~\cite{KAGRA:2021duu}. These applications require further
development of the fractional training within hierarchical population
models~\cite{Isi:2022cii}, including training schemes that account for unequal
information across events, such as generalized FBF
constructions~\cite{DeSantis:2001ConsistentFBF}.  In addition, here we only
consider the nested models to provide a clear illustration of the BF's
sensitivity to the prior ranges and how the FBF can reduce this sensitivity.
More generally, the FBF also applies to non-nested hypotheses.  Examples include
comparisons between alternative functional forms for compact-binary population
models~\cite{KAGRA:2021duu} and between different lens mass profiles in GW
lensing analyses~\cite{Wright:2021cbn}.  We expect FBFs to become a routine
tool, to aid GW model comparison and provide a more robust basis for
interpreting current and future observations when prior information is limited.

\begin{acknowledgments}
This work is supported by the National Natural Science Foundation of China
(123B2043, 12573042, 12405052), the Beijing Natural Science Foundation
(1242018), the Max Planck Partner Group Program funded by the Max Planck
Society, and the High-performance Computing Platform of Peking University.  J.Z.
is supported by the Fund of Henan Academy of Sciences (241841220, 20252345002,
20260645001).  We thank the LIGO Scientific Collaboration and the Virgo
Collaboration for making the design sensitivity curves publicly available.
\end{acknowledgments}

\bibliography{refs}

\appendix

\section{Asymptotic Expansions for Gravitational-Wave Model Comparison}
\label{app:asymptotic derivations}

We derive the waveform-fitting, evidence, and likelihood-ratio expansions used
in Sec.~\ref{sec:asymptotic}, retaining the notation introduced there.  The main
derivations apply to situations such as the 0PN test, where the deviation
parameter can take values on either side of GR and contributes a leading
waveform correction proportional to the deviation parameter itself.  We consider
likelihood peaks for which the data constrain all fitted parameter directions
(nonsingular Fisher matrices), allowing a local quadratic expansion, with
smooth, nonvanishing priors over the peak and boundaries sufficiently far away.
The massive-graviton test requires separate treatment near GR because $m_g\geq0$
and the leading waveform correction is proportional to $m_g^2$, discussed in
Sec.~\ref{app:massive graviton asymptotics}.

\subsection{Maximum-Likelihood Fitting and Local Curvatures}
\label{app:mle true value scaling}

Let $\tilde{\bmt}$ and $\tilde{\bmxi}=\{\tilde{\bmt},\tilde\lambda\}$ denote the
injected parameters, and introduce the tilded quantities
\begin{equation}
    \tilde{\bm h}:=\bm h(\tilde{\bmt})\,,
    \qquad
    \tilde{\bm H}:=\bm H(\tilde{\bmxi})\,,
    \qquad
    \delta\tilde{\bm h}:=\tilde{\bm H}-\tilde{\bm h}\,,
\end{equation}
which are proportional to the SNR $\rho$. The noise projections such as $(\bm
n,\tilde{\bm H}_{,\mu})$ also scale as ${\cal O}(\rho)$. The Fisher matrices
$\tilde{F}^{\mathrm{I}}$ and $\tilde{F}^{\mathrm{II}}$ scale as ${\cal
O}(\rho^2)$ and their inverses as ${\cal O}(\rho^{-2})$.

When $M_{\mathrm{II}}$ is true, the data are $\bm d=\tilde{\bm H}+\bm n$. Define
the shift of the extended-model fit from the injected parameters by
$\delta\bmxi:=\hat{\bmxi}_{\mathrm{II}}-\tilde{\bmxi}$.  Expanding the waveform
around the injection gives
\begin{equation}
    \hat{\bm H}
    =\tilde{\bm H}
    +\tilde{\bm H}_{,\mu}\delta\xi^\mu
    +{\cal O}(\rho\delta\xi^2)\,.
\end{equation}
The maximum-likelihood condition $(\bm d-\hat{\bm H},\hat{\bm H}_{,\mu})=0$ then
becomes
\begin{equation}
    0=(\bm n,\tilde{\bm H}_{,\mu})
    -\tilde F^{\mathrm{II}}_{\mu\nu}\delta\xi^\nu
    +{\cal O}(\rho^2\delta\xi^2)+{\cal O}(\rho\delta\xi)\,.
\end{equation}
The noise term is ${\cal O}(\rho)$ and the Fisher matrix is ${\cal O}(\rho^2)$.
Expanding $\delta \bmxi$ in a series in $\rho^{-1}$ shows that its leading term
is of order $\rho^{-1}$~\cite{Vallisneri:2007ev}, so
\begin{equation}
    \delta\bmxi={\cal O}(\rho^{-1})\,.
    \label{eq:app correct model shift}
\end{equation}
The waveform change caused by this shift is therefore ${\cal O}(1)$, and
\begin{equation}
    \begin{aligned}
        \hat{\bm H}-\tilde{\bm H}&={\cal O}(1)\,,\\
        \bm d-\hat{\bm H}&={\cal O}(1)\,,\\
        \hat{\bm H}_{,\mu}-\tilde{\bm H}_{,\mu}&={\cal O}(1)\,.
    \end{aligned}
\end{equation}
Physically, the fit absorbs part of the noise through the parameter adjustment,
leaving a noise residual of order unity.

When fitting the same data with $M_{\mathrm{I}}$, the data are $\bm d=\tilde{\bm
h}+\delta\tilde{\bm h}+\bm n$, where $\delta\tilde{\bm h}={\cal
O}(\epsilon\rho)$. Defining $\delta\bmt_{\mathrm{I}} :=
\hat{\bmt}_{\mathrm{I}}-\tilde{\bmt}$, the maximum-likelihood condition is 
\begin{equation}
    \begin{aligned}
        0
        ={}&(\delta\tilde{\bm h}+\bm n,\tilde{\bm h}_{,\alpha})
          -\tilde F^{\mathrm{I}}_{\alpha\beta}\delta\theta_{\mathrm{I}}^{\beta}
          \\
        &+{\cal O}(\epsilon\rho^2\delta\theta_{\mathrm{I}})
          +{\cal O}(\rho\delta\theta_{\mathrm{I}})
          +{\cal O}(\rho^2\delta\theta_{\mathrm{I}}^2)\,.
    \end{aligned}
\end{equation}
Solving to leading order in $\epsilon$ and
$\rho^{-1}$ gives
\begin{equation}
    \delta\theta_{\mathrm{I}}^{\alpha}
    ={\cal O}(\epsilon)+{\cal O}(\rho^{-1})\,.
    \label{eq:app incorrect model shift}
\end{equation}
The ${\cal O}(\epsilon)$ shift indicates that the fit absorbs a part of the
waveform deviation by adjusting the common parameters $\bmt$, and an
identifiable deviation leaves a waveform mismatch of order $\epsilon\rho$ after
this adjustment.  The waveform expansion consequently gives
\begin{equation}
    \begin{aligned}
        \hat{\bm h}-\tilde{\bm h}&={\cal O}(\epsilon\rho)+{\cal O}(1)\,,\\
        \bm d-\hat{\bm h}&={\cal O}(\epsilon\rho)+{\cal O}(1)\,,\\
        \hat{\bm h}_{,\alpha}-\tilde{\bm h}_{,\alpha}
        &={\cal O}(\epsilon\rho)+{\cal O}(1)\,.
    \end{aligned}
\end{equation}

When $M_{\mathrm{I}}$ is true, $\tilde\lambda=0$ and $\delta\tilde{\bm h}=0$, so
both models contain the injected waveform.  The maximum-likelihood conditions
then give ${\cal O}(\rho^{-1})$ parameter shifts, yielding ${\cal O}(1)$
differences between the data, the injected waveform, and the best-fit waveform
under either model.

These fitted residuals and derivative shifts determine the local likelihood
curvatures. The Hessian matrices of the negative log likelihoods in both models
are
\begin{equation}
        G^{\mathrm{I}}_{\alpha\beta}
    =\hat F^{\mathrm{I}}_{\alpha\beta}+K^{\mathrm{I}}_{\alpha\beta}\,,\qquad
    G^{\mathrm{II}}_{\mu\nu}
    =\hat F^{\mathrm{II}}_{\mu\nu}+K^{\mathrm{II}}_{\mu\nu}\,,
\end{equation}
where
\begin{equation}
\begin{aligned}
    \hat F^{\mathrm{I}}_{\alpha\beta}
    &=(\hat{\bm h}_{,\alpha},\hat{\bm h}_{,\beta})\,,
    &\hat F^{\mathrm{II}}_{\mu\nu}
    &=(\hat{\bm H}_{,\mu},\hat{\bm H}_{,\nu})\,,\\
    K^{\mathrm{I}}_{\alpha\beta}
    &=(\hat{\bm h}-\bm d,\hat{\bm h}_{,\alpha\beta})\,,
    &K^{\mathrm{II}}_{\mu\nu}
    &=(\hat{\bm H}-\bm d,\hat{\bm H}_{,\mu\nu})\,.
\end{aligned}
\label{eq:app observed curvatures}
\end{equation}
The hats on the Fisher matrices distinguish their fitted-point values from the
injected-point matrices. From the scaling of the fitted residuals and
derivatives above, one finds
\begin{align}
    \hat F^{\mathrm{I}}-\tilde{F}^{\mathrm{I}}
    &={\cal O}(\epsilon\rho^2)+{\cal O}(\rho)\,,
    &K^{\mathrm{I}}&={\cal O}(\epsilon\rho^2)+{\cal O}(\rho)\,,
    \notag\\
    \hat F^{\mathrm{II}}-\tilde{F}^{\mathrm{II}}
    &={\cal O}(\rho)\,,
    &K^{\mathrm{II}}&={\cal O}(\rho)\,,
\end{align}
when $M_{\mathrm{II}}$ is true. When $M_{\mathrm{I}}$ is true, the ${\cal
O}(\epsilon)$ terms are absent. The tilded Fisher matrices here are simply
denoted as $F$ in Sec.~\ref{sec:asymptotic}.

Combining these estimates with the normalized Fisher matrices $\bar
F=\rho^{-2}\tilde F$, one finds the leading scaling of the observed curvatures
\begin{equation}
    \begin{aligned}
        G^{\mathrm{I}}
        &=\begin{cases}
            \rho^2[\bar F^{\mathrm{I}}+{\cal O}(\rho^{-1})]\,,
            &M_{\mathrm{I}}\ {\mathrm{true}}\,,\\[2mm]
            \rho^2[\bar F^{\mathrm{I}}+{\cal O}(\epsilon)+{\cal O}(\rho^{-1})]\,,
            &M_{\mathrm{II}}\ {\mathrm{true}}\,,
        \end{cases}\\[2mm]
        G^{\mathrm{II}}
        &=\rho^2[\bar F^{\mathrm{II}}+{\cal O}(\rho^{-1})]\,,
    \end{aligned}
    \label{eq:app curvature scaling}
\end{equation}
with only ${\cal O}(\epsilon)+{\cal O}(\rho^{-1})$ relative corrections with
respect to the Fisher matrices at the injected parameters.

\subsection{Evidence Integrals and Fractional Evidences}
\label{app:laplace expansions draft}

To evaluate the integrals in the BF and FBF, we expand the log likelihoods in
Eq.~\eqref{eq:GW likelihood} around their maximum-likelihood points, giving
\begin{equation}
    \begin{aligned}
        -\ln L_{\mathrm{I}}(\bmt)
        ={}&-\ln\hat L_{\mathrm{I}}
        +\frac{1}{2}G^{\mathrm{I}}_{\alpha\beta}
        \Delta\theta_{\mathrm{I}}^{\alpha}\Delta\theta_{\mathrm{I}}^{\beta}
        +{\cal O}(\rho^2\Delta\theta_{\mathrm{I}}^3)\,,
        \\
        -\ln L_{\mathrm{II}}(\bmxi)
        ={}&-\ln\hat L_{\mathrm{II}}
        +\frac{1}{2}G^{\mathrm{II}}_{\mu\nu}
        \Delta\xi^{\mu}\Delta\xi^{\nu}
        +{\cal O}(\rho^2\Delta\xi^3)\,,
    \end{aligned}
    \label{eq:app laplace draft local likelihood}
\end{equation}
where the integration displacements are
$\Delta\bmt_{\mathrm{I}}=\bmt-\hat{\bmt}_{\mathrm{I}}$ and
$\Delta\bmxi=\bmxi-\hat{\bmxi}_{\mathrm{II}}$. $G^{\mathrm{I}}$ and
$G^{\mathrm{II}}$ are those obtained in Eq.~\eqref{eq:app curvature scaling} and
scale as ${\cal O}(\rho^2)$. Therefore, the dominant integration widths are
${\cal O}(\rho^{-1})$, and the cubic  terms in Eq.~\eqref{eq:app laplace draft
local likelihood} contribute at relative order ${\cal O}(\rho^{-1})$ to the
quadratic terms in the integrals. Assuming the prior densities are smooth across
the dominant integration regions, they can be expanded as, taking
$\pi_{\mathrm{I}}(\bmt)$ as an example,
\begin{equation}
        \pi_{\mathrm{I}}(\bmt)
        ={}\hat\pi_{\mathrm{I}}\bigl[
        1+(\partial_\alpha\ln\pi_{\mathrm{I}})\big|_{\hat{\bmt}_{\mathrm{I}}}
        \Delta\theta_{\mathrm{I}}^{\alpha}+{\cal O}(\Delta\theta_{\mathrm{I}}^2)\bigr]\,,
    \label{eq:app laplace draft prior expansion}
\end{equation}
where the prior derivatives do not scale with $\rho$. Thus, the linear and
higher-order terms in the prior expansion contribute relative corrections of at
most ${\cal O}(\rho^{-1})$ in the integrals.  The same expansion applies to
$\pi_{\mathrm{II}}(\bmxi)$. Combining these expansions, the integrals in
calculating the evidences are Gaussian to leading order, yielding
\begin{equation}
    \begin{aligned}
        Z_{\mathrm{I}}
        ={}&\hat\pi_{\mathrm{I}}\hat L_{\mathrm{I}}
        (2\pi)^{p_{\mathrm{I}}/2}|G^{\mathrm{I}}|^{-1/2}
        \times[1+{\cal O}(\rho^{-1})]\,,
        \\[2mm]
        Z_{\mathrm{II}}
        ={}&\hat\pi_{\mathrm{II}}\hat L_{\mathrm{II}}
        (2\pi)^{p_{\mathrm{II}}/2}|G^{\mathrm{II}}|^{-1/2}
        \times[1+{\cal O}(\rho^{-1})]\,.
    \end{aligned}
    \label{eq:app laplace draft curvature evidence}
\end{equation}
Further substituting the scaling of $G^{\mathrm{I}}$ and $G^{\mathrm{II}}$ in
Eq.~\eqref{eq:app curvature scaling} gives
\begin{align}
    Z_{\mathrm{I}}
    &=
    \hat\pi_{\mathrm{I}}\hat L_{\mathrm{I}}
    (2\pi)^{p_{\mathrm{I}}/2}
    \rho^{-p_{\mathrm{I}}}
    |\bar{F}^{\mathrm{I}}|^{-1/2}
    \big[1+{\cal O}(\epsilon)+{\cal O}(\rho^{-1})\big]\,,
    \notag
    \\[2mm]
    Z_{\mathrm{II}}
    &=
    \hat\pi_{\mathrm{II}}\hat L_{\mathrm{II}}
    (2\pi)^{p_{\mathrm{II}}/2}
    \rho^{-p_{\mathrm{II}}}
    |\bar{F}^{\mathrm{II}}|^{-1/2}
    \big[1+{\cal O}(\rho^{-1})\big]\,.
\end{align}
These are the evidence expansions in Eq.~\eqref{eq:evidence asym}, and the
${\cal O}(\epsilon)$ term is absent when $M_{\mathrm{I}}$ is true.

For the powered likelihoods, raising $L_M$ to a positive power $b$ leaves the
maximum unchanged and multiplies the curvature by $b$. The dominant integration
widths therefore become ${\cal O}(\rho_{\mathrm{train}}^{-1})$, where
$\rho_{\mathrm{train}}=\sqrt b\,\rho$. Assuming $\rho_{\mathrm{train}}\gg 1$ for
the same local expansions to apply, the integration corrections are at most
${\cal O}(\rho_{\mathrm{train}}^{-1})$. The powered evidence in
Eq.~\eqref{eq:powered evidence} then has similar expansions to the ordinary
evidence, 
\begin{equation}
    \begin{aligned}
        Z_{\mathrm{I}}(b)
        ={}&\hat\pi_{\mathrm{I}}\hat L_{\mathrm{I}}^{b}
        (2\pi)^{p_{\mathrm{I}}/2}b^{-p_{\mathrm{I}}/2}
        \rho^{-p_{\mathrm{I}}}|\bar{F}^{\mathrm{I}}|^{-1/2}
        \\
        {}&\times\big[1+{\cal O}(\epsilon)+{\cal O}(\rho^{-1})
        +{\cal O}(\rho_{\mathrm{train}}^{-1})\big]\,,
        \\[2mm]
        Z_{\mathrm{II}}(b)
        ={}&\hat\pi_{\mathrm{II}}\hat L_{\mathrm{II}}^{b}
        (2\pi)^{p_{\mathrm{II}}/2}b^{-p_{\mathrm{II}}/2}
        \rho^{-p_{\mathrm{II}}}|\bar{F}^{\mathrm{II}}|^{-1/2}
        \\
        {}&\times\big[1+{\cal O}(\rho^{-1})
        +{\cal O}(\rho_{\mathrm{train}}^{-1})\big]\,.
    \end{aligned}
\end{equation}
Taking the ratio of the ordinary and powered evidences gives the
fractional-evidence expansions in Eq.~\eqref{eq:fbf evidence asymptotic}, and
the ${\cal O}(\epsilon)$ term is also absent when $M_{\mathrm{I}}$ is true.

\subsection{Likelihood Ratio and Posterior Deviation}
\label{app:likelihood ratio posterior}

We first define the fitted-waveform difference $\Delta\hat{\bm h}:=\hat{\bm
H}-\hat{\bm h}$, where $\hat{\bm H}$ and $\hat{\bm h}$ are the
maximum-likelihood waveforms under $M_{\mathrm{II}}$ and $M_{\mathrm{I}}$,
respectively.  Using Eq.~\eqref{eq:GW likelihood}, the LR can be written as
\begin{equation}
        2\ln l
        ={}(\Delta\hat{\bm h},\Delta\hat{\bm h})
        +2(\bm d-\hat{\bm H},\Delta\hat{\bm h})\,.
    \label{eq:app laplace draft lr residual}
\end{equation}
The two terms are the squared SNR of $\Delta \hat{\bm h}$ and twice its inner
product with the residual of the extended-model fit. 

When $M_{\mathrm{I}}$ is true, both models contain the injected waveform, and
their fitted waveforms differ from it by ${\cal O}(1)$. Therefore,
$\Delta\hat{\bm h}={\cal O}(1)$ and $\bm d-\hat{\bm H}={\cal O}(1)$, so both
terms in Eq.~\eqref{eq:app laplace draft lr residual} are ${\cal O}(1)$.  When
$M_{\mathrm{II}}$ is true, we have
\begin{equation}
    \Delta\hat{\bm h}
    =(\hat{\bm H}-\tilde{\bm H})
    +\delta\tilde{\bm h}
    -(\hat{\bm h}-\tilde{\bm h})\,.
\end{equation}
The first term is ${\cal O}(1)$, while the other two contain contributions of
order ${\cal O}(\epsilon\rho)$. Thus, $\Delta\hat{\bm h}={\cal
O}(\epsilon\rho)+{\cal O}(1)$.  The SNR term contributes ${\cal
O}(\epsilon^2\rho^2)+{\cal O}(\epsilon\rho)+{\cal O}(1)$, whereas $\bm
d-\hat{\bm H}={\cal O}(1)$ makes the residual term ${\cal O}(\epsilon\rho)+{\cal
O}(1)$. Combining these estimates gives
\begin{equation}
    2\ln l=
    \begin{cases}
        {\cal O}(1)\,,
        &M_{\mathrm{I}}\ {\mathrm{true}}\,,\\[2mm]
        {\cal O}(\epsilon^2\rho^2)+{\cal O}(\epsilon\rho)+{\cal O}(1)\,,
        &M_{\mathrm{II}}\ {\mathrm{true}}\,.
    \end{cases}
    \label{eq:app laplace draft lr scaling}
\end{equation}
These are the LR orders used in Sec.~\ref{sec:asymptotic}.

We next relate the LR to the marginal posterior of a single additional parameter
$\lambda$, with the nested model obtained at $\lambda=0$.  We start from the
maximum-likelihood equation of $M_{\mathrm{I}}$,
\begin{equation}
    0=\partial_\alpha\ln L_{\mathrm{I}}
    (\hat{\bmt}_{\mathrm{I}})\,.
    \label{eq:app mle condition I}
\end{equation}
Since $L_{\mathrm{I}}(\bmt) =L_{\mathrm{II}}(\bmt,0)$, we can express this
condition through the extended-model likelihood. To relate the two
maximum-likelihood points, we first expand $\partial_\alpha\ln L_{\mathrm{II}}$
about the extended-model maximum $\hat{\bmxi}_{\mathrm{II}}
=\{\hat{\bmt}_{\mathrm{II}},\hat\lambda_{\mathrm{II}}\}$,
\begin{equation}
    \begin{aligned}
        \partial_\alpha\ln L_{\mathrm{II}}(\bmxi)
        ={}\bigg[\int_0^1
        [\partial_\alpha\partial_\mu\ln L_{\mathrm{II}}]
        _{\hat{\bmxi}_{\mathrm{II}}
        +t(\bmxi-\hat{\bmxi}_{\mathrm{II}})}
        \rmd t\bigg](\xi^\mu-\hat\xi_{\mathrm{II}}^\mu)\,,
    \end{aligned}
    \label{eq:app mle condition I expansion}
\end{equation}
where we have used the maximum-likelihood condition of $M_{\mathrm{II}}$,
$\partial_\mu\ln L_{\mathrm{II}}(\hat{\bmxi}_{\mathrm{II}})=0$. When
substituting $\hat{\bmxi}_{\mathrm{I}}=\{\hat{\bmt}_{\mathrm{I}},0\}$, the
left-hand side of Eq.~\eqref{eq:app mle condition I expansion} vanishes since it
is the maximum-likelihood condition of $M_{\mathrm{I}}$. On the right-hand side,
the parameter differences are 
\begin{equation}
    \hat{\bmxi}_{\mathrm{I}}-\hat{\bmxi}_{\mathrm{II}} =
    \{\hat{\bmt}_{\mathrm{I}}-\hat{\bmt}_{\mathrm{II}},
    0-\hat\lambda_{\mathrm{II}}\} =
    \{\delta\bmt_{\mathrm{I}}-\delta\bmt_{\mathrm{II}},
    -\hat\lambda_{\mathrm{II}}\}\,,
\end{equation}
and all these differences are ${\cal O}(\epsilon)+{\cal O}(\rho^{-1})$. The
second derivatives thus differ from their values at $\hat{\bmxi}_{\mathrm{II}}$
along the integral segment by ${\cal O}(\epsilon)+{\cal O}(\rho^{-1})$ relative
corrections.  Summarizing these results, Eq.~\eqref{eq:app mle condition I
expansion} becomes
\begin{equation}
    \begin{aligned}
        0 = {}&\partial_\alpha\ln L_{\mathrm{II}}(\hat{\bmxi}_{\mathrm{I}})\\
        ={} & \bigg[\partial_\alpha\partial_\mu\ln L_{\mathrm{II}}
        (\hat{\bmxi}_{\mathrm{II}}) +{\cal O}(\epsilon\rho^2)+{\cal
        O}(\rho)\bigg] (\hat{\xi}_{\mathrm{I}}^\mu -\hat\xi_{\mathrm{II}}^\mu)
        \\
        ={}&-[G^{\mathrm{II}}_{\alpha\beta} +{\cal O}(\epsilon\rho^2)+{\cal
        O}(\rho)] \times(\delta\theta_{\mathrm{I}}^\beta
        -\delta\theta_{\mathrm{II}}^\beta)
        \\
        &+[G^{\mathrm{II}}_{\alpha\lambda}
        +{\cal O}(\epsilon\rho^2)+{\cal O}(\rho)]\times\hat\lambda_{\mathrm{II}}\,.
    \end{aligned}
    \label{eq:app mle condition I expanded}
\end{equation}

Next, we express the common-parameter difference
$\delta\theta_{\mathrm{I}}^\alpha-\delta\theta_{\mathrm{II}}^\alpha$ in terms of
the additional-parameter difference $\hat\lambda_{\mathrm{II}}$.  Denoting the
block of $G^{\mathrm{II}}$ corresponding to the common parameters $\bmt$ as
$G^{\mathrm{II}}_{\bmt}\sim {\cal O}(\rho^2)$, we have
\begin{equation}
    \begin{aligned}
        [G^{\mathrm{II}}_{\bmt}
        +{\cal O}(\epsilon\rho^2)+{\cal O}(\rho)]^{-1}
        ={}(G^{\mathrm{II}}_{\bmt})^{-1}&+{\cal O}(\epsilon\rho^{-2})+{\cal O}(\rho^{-3})\,.
    \end{aligned}
\end{equation}
Multiplying Eq.~\eqref{eq:app mle condition I expanded} by this inverse gives
\begin{equation}
    \begin{aligned}
        \delta\theta_{\mathrm{I}}^\alpha
        -\delta\theta_{\mathrm{II}}^\alpha
        ={}\hat\lambda_{\mathrm{II}}\big[
        (G^{\mathrm{II}}_{\bmt})^{-1\,\alpha\beta}
        G^{\mathrm{II}}_{\beta\lambda}+{\cal O}(\epsilon)+{\cal O}(\rho^{-1})\big]\,.
    \end{aligned}
    \label{eq:app lr common refit}
\end{equation}
This equation describes how their best-fit values shift as $\lambda$ is changed
from $\hat\lambda_{\mathrm{II}}$ to zero, and the shifts are linear in
$\hat\lambda_{\mathrm{II}}$ to leading order.

The LR compares the likelihoods at the two maximum-likelihood points, or
equivalently the profile likelihood $L_{\mathrm{II}}(\bmt(\lambda),\lambda)$ at
$\lambda=0$ and $\lambda=\hat\lambda_{\mathrm{II}}$ with $\bmt(\lambda)$ being
the maximum-likelihood parameters at fixed $\lambda$. Therefore, we express the
LR in terms of the profile likelihood and its derivative with respect to
$\lambda$,
\begin{equation}
    \begin{aligned}
        2\ln l
        ={}&2\big[\ln L_{\mathrm{II}}
        (\hat{\bmt}_{\mathrm{II}},
        \hat\lambda_{\mathrm{II}})-\ln L_{\mathrm{II}}
        (\hat{\bmt}_{\mathrm{I}},0)\big]
        \\
        ={}&2\int_0^{\hat\lambda_{\mathrm{II}}}
        \frac{\rmd}{\rmd\lambda}
        \ln L_{\mathrm{II}}(\bmt(\lambda),\lambda)
        \rmd\lambda
        \\
        ={}&2\int_0^{\hat\lambda_{\mathrm{II}}}
        \partial_\lambda\ln L_{\mathrm{II}}
        (\bmt(\lambda),\lambda)\rmd\lambda\,.
    \end{aligned}
    \label{eq:app lr common refit integral}
\end{equation}
The last equality follows from $\partial_\alpha\ln L_{\mathrm{II}}
(\bmt(\lambda),\lambda)=0$ by the definition of profile likelihood. Similar to
the derivation of Eq.~\eqref{eq:app mle condition I expanded},
$\partial_\lambda\ln L_{\mathrm{II}}$ can be expanded as
\begin{equation}
    \begin{aligned}
        \partial_\lambda\ln L_{\mathrm{II}}
        (\bmt(\lambda),\lambda)
        {}&=-[G^{\mathrm{II}}_{\lambda\alpha}
        +{\cal O}(\epsilon\rho^2)+{\cal O}(\rho)]
        (\theta^\alpha(\lambda)-\hat\theta_{\mathrm{II}}^\alpha)
        \\
        &\phantom{={}}-[G^{\mathrm{II}}_{\lambda\lambda}
        +{\cal O}(\epsilon\rho^2)+{\cal O}(\rho)]
        (\lambda-\hat\lambda_{\mathrm{II}})\,,
    \end{aligned}
\end{equation}
and repeating the derivation of Eq.~\eqref{eq:app lr common refit} gives the
common-parameter displacement,
\begin{equation}
    \begin{aligned}
        \theta^\alpha(\lambda)-\hat\theta_{\mathrm{II}}^\alpha
        =(\hat\lambda_{\mathrm{II}}-\lambda)\big[
        (G^{\mathrm{II}}_{\bmt})^{-1\,\alpha\beta}
        G^{\mathrm{II}}_{\beta\lambda}+{\cal O}(\epsilon)+{\cal O}(\rho^{-1})\big]\,.
    \end{aligned}
\end{equation}
Substituting these two relations into the LR integral gives
\begin{equation}
    \begin{aligned}
        2\ln l
        ={}&2\int_0^{\hat\lambda_{\mathrm{II}}}(\hat\lambda_{\mathrm{II}}-\lambda)\rmd\lambda\\
        & \times \big[
        G^{\mathrm{II}}_{\lambda\lambda}
        -G^{\mathrm{II}}_{\lambda\alpha}
        (G^{\mathrm{II}}_{\bmt})^{-1\,\alpha\beta}
        G^{\mathrm{II}}_{\beta\lambda}\big][1+{\cal O}(\epsilon)+{\cal O}(\rho^{-1})]
        \\
        ={}&\hat\lambda_{\mathrm{II}}^2\big[
        G^{\mathrm{II}}_{\lambda\lambda}
        -G^{\mathrm{II}}_{\lambda\alpha}
        (G^{\mathrm{II}}_{\bmt})^{-1\,\alpha\beta}
        G^{\mathrm{II}}_{\beta\lambda}\big]
        [1+{\cal O}(\epsilon)+{\cal O}(\rho^{-1})]
        \\
        ={}&\frac{\hat\lambda_{\mathrm{II}}^2}
        {[(G^{\mathrm{II}})^{-1}]^{\lambda\lambda}}
        [1+{\cal O}(\epsilon)+{\cal O}(\rho^{-1})]\,.
    \end{aligned}
    \label{eq:app lr observed curvature}
\end{equation}
In the last step, we have used the block-inverse identity
\begin{equation}
        G^{\mathrm{II}}_{\lambda\lambda}
        -G^{\mathrm{II}}_{\lambda\alpha}
        (G^{\mathrm{II}}_{\bmt})^{-1\,\alpha\beta}
        G^{\mathrm{II}}_{\beta\lambda}
    =\frac{1}{[(G^{\mathrm{II}})^{-1}]^{\lambda\lambda}}\,.
\end{equation}

Finally, in the high-SNR limit, the posterior is locally Gaussian, and the
posterior covariance is well approximated by the inverse of the observed
curvature $G$ at the leading order. The marginal posterior variance of $\lambda$
can be expressed as
\begin{equation}
    \sigma_\lambda^2
    =[(G^{\mathrm{II}})^{-1}]^{\lambda\lambda}
    [1+{\cal O}(\rho^{-1})]\,,
\end{equation}
and we write the LR in terms of the posterior-based quantities
$\hat\lambda_{\mathrm{II}}$ and $\sigma_\lambda^2$
\begin{equation}
    2\ln l
    =\frac{\hat\lambda_{\mathrm{II}}^2}{\sigma_\lambda^2}
    [1+{\cal O}(\epsilon)+{\cal O}(\rho^{-1})]\,,
    \label{eq:app lr posterior deviation}
\end{equation}
where the ${\cal O}(\epsilon)$ term is absent when $M_{\mathrm{I}}$ is true.
This is the posterior-deviation relation in Eq.~\eqref{eq:posterior deviation
asymptotic}. 

\subsection{The Massive-Graviton Boundary Case}
\label{app:massive graviton asymptotics}

For a fixed nonzero $m_g$ injection, the preceding fitting, evidence, and LR
expansions apply once both the full and powered likelihoods are localized around
peaks well separated from $m_g=0$. We therefore focus on GR injections.  Since
the leading waveform correction is proportional to $m_g^2$, we take
$\lambda=m_g^2\geq0$ and evaluate $G^{\mathrm{II}}$ in the coordinates
$\{\bmt,\lambda\}$.  First assume that the noise produces a positive fitted
$\hat\lambda_{\mathrm{II}}$, so that the usual maximum-likelihood conditions
$\partial_\mu\ln L_{\mathrm{II}}=0$ apply.  The fitting results of
Sec.~\ref{app:mle true value scaling} give $\hat\lambda_{\mathrm{II}}={\cal
O}(\rho^{-1})$, while $[(G^{\mathrm{II}})^{-1}]^{\lambda\lambda}={\cal
O}(\rho^{-2})$.  Equation~\eqref{eq:app lr observed curvature} then yields
\begin{equation}
    2\ln l
    =\frac{\hat\lambda_{\mathrm{II}}^2}
    {[(G^{\mathrm{II}})^{-1}]^{\lambda\lambda}}
    [1+{\cal O}(\rho^{-1})]={\cal O}(1)\,.
\end{equation}
The positive mass fit thus improves the likelihood by fitting noise, without
systematic growth of the LR with SNR.

For the evidence integrals, we consider the uniform prior $m_g\sim{\cal
U}(0,m_g^{\mathrm{w}})$ in plotting Fig.~\ref{fig:asymptotic comparison}, so
that $\pi_{\mathrm{II}}(\bmt,m_g)=\pi_{\mathrm{I}}(\bmt)/m_g^{\mathrm{w}}$.
Similar to the derivation of Eq.~\eqref{eq:app lr posterior deviation}, we write
the powered evidence integral for $M_{\mathrm{II}}$ in terms of the profile
likelihood
\begin{equation}
    \begin{aligned}
        Z_{\mathrm{II}}(b)
        ={}&\frac{1}{m_g^{\mathrm{w}}}\int_0^{m_g^{\mathrm{w}}}
        L_{\mathrm{II}}(\bmt(\lambda),\lambda)^b
        \\
        &\times\bigg[\int\pi_{\mathrm{I}}(\bmt)
        \bigg(\frac{L_{\mathrm{II}}(\bmt,\lambda)}
        {L_{\mathrm{II}}(\bmt(\lambda),\lambda)}\bigg)^b
        \rmd\bmt\bigg]\rmd m_g\,,
    \end{aligned}
    \label{eq:app mg profile evidence draft II}
\end{equation}
where $\bmt(\lambda)$ is the maximum-likelihood point at fixed $\lambda$. For
$M_{\mathrm{I}}$, the profile likelihood is evaluated at $\lambda=0$ and
\begin{equation}
    Z_{\mathrm{I}}(b)
    =L_{\mathrm{II}}^b 
        (\hat{\bmt}_{\mathrm{I}},0)\int\pi_{\mathrm{I}}(\bmt)
    \bigg(\frac{
L_{\mathrm{II}}(\bmt,0)}{L_{\mathrm{II}}(\hat{\bmt}_{\mathrm{I}},0)
    }\bigg)^b
    \rmd\bmt\,,
    \label{eq:app mg profile evidence draft I}
\end{equation}
where we again used $L_{\mathrm{I}}(\bmt)=L_{\mathrm{II}}(\bmt,0)$.

The remaining common-parameter integrals can be evaluated using the Gaussian
integration in Eq.~\eqref{eq:app laplace draft curvature evidence}, yielding the
same leading factor $\hat\pi_{\mathrm{I}}(2\pi/b)^{p_{\mathrm{I}}/2}
|G^{\mathrm{I}}|^{-1/2}$ for both. Changes of the common-parameter peak
$\hat{\bmt}(\lambda)$, curvature $G^{\mathrm{I}}$, and prior density
$\pi_{\mathrm{I}}$ across the full and powered integration regions contribute
relative ${\cal O}(\rho^{-1})+{\cal O}(\rho_{\mathrm{train}}^{-1})$ corrections.
Their cancellation at leading order therefore gives
\begin{equation}
    \begin{aligned}
        \frac{Z_{\mathrm{II}}(b)}{Z_{\mathrm{I}}(b)}
        ={}&\frac{1}{m_g^{\mathrm{w}}}\int_0^{m_g^{\mathrm{w}}}
        \bigg[\frac{L_{\mathrm{II}}
        (\bmt(\lambda),\lambda)}{ 
            L_{\mathrm{II}}(\hat{\bmt}_{\mathrm{I}},0)
        }\bigg]^b
        \rmd m_g
        \\
        &\times[1+{\cal O}(\rho^{-1})+{\cal O}(\rho_{\mathrm{train}}^{-1})]\,.
    \end{aligned}
    \label{eq:app mg profile evidence}
\end{equation}

Similar to the derivation of Eq.~\eqref{eq:app lr observed curvature}, we can
expand the profile likelihood in Eq.~\eqref{eq:app mg profile evidence} about
the maximum-likelihood point $\hat\lambda_{\mathrm{II}}$, and express the
profile-likelihood ratio in the integrand as
\begin{equation}
    \begin{aligned}
        \ln\frac{L_{\mathrm{II}}
        (\bmt(\lambda),\lambda)}{
            L_{\mathrm{II}}(\hat{\bmt}_{\mathrm{I}},0)
        }
        =\frac{\hat\lambda_{\mathrm{II}}\lambda-\lambda^2/2}
        {[(G^{\mathrm{II}})^{-1}]^{\lambda\lambda}}+ O\big(\rho^2
        [\lambda^3+\hat\lambda_{\mathrm{II}}^2\lambda]\big)\,.
    \end{aligned}
    \label{eq:app mg quartic likelihood}
\end{equation}
Next, we introduce 
\begin{align}
    k&=b^{1/4}
    \big([(G^{\mathrm{II}})^{-1}]^{\lambda\lambda}\big)^{-1/4}= 
    {\cal O}(\rho^{1/2}_{\mathrm{train}})\,,
    \\
    z&=\frac{\hat\lambda_{\mathrm{II}}}
    {\sqrt{[(G^{\mathrm{II}})^{-1}]^{\lambda\lambda}}}={\cal O}(1)\,,
\end{align}
and change the integration variable to $u=km_g$.  Substituting Eq.~\eqref{eq:app
mg quartic likelihood} into Eq.~\eqref{eq:app mg profile evidence} gives
\begin{align}
    \frac{Z_{\mathrm{II}}(b)}{Z_{\mathrm{I}}(b)}
    ={}&\frac{{\displaystyle\int_0^{km_g^{\mathrm{w}}}}
    \exp\Big\{\sqrt b\,z u^2-u^4/2
    +{\cal O}(\rho_{\mathrm{train}}^{-1})\Big\}\rmd u}{km_g^{\mathrm{w}}}\notag
    \\
    &\times[1+{\cal O}(\rho^{-1})+{\cal O}(\rho_{\mathrm{train}}^{-1})]\notag
    \\
    ={}&\frac{{\displaystyle\int_0^{\infty}}
    \exp\Big\{\sqrt b\,z u^2-u^4/2\Big\}\rmd u}{km_g^{\mathrm{w}}}\notag
    \\
        &\times[1+{\cal O}(\rho^{-1})+{\cal O}(\rho_{\mathrm{train}}^{-1})]\,.
\end{align}
In the second equality, the ${\cal O}(\rho_{\mathrm{train}}^{-1})$ term in the
exponent contributes a relative correction of ${\cal
O}(\rho_{\mathrm{train}}^{-1})$ to the integral, which is absorbed into the
overall ${\cal O}(\rho_{\mathrm{train}}^{-1})$ term. We have also extended the
upper limit of the integral to infinity, since $km_g^{\mathrm{w}}\gg1$ for
sufficiently large $\rho_{\mathrm{train}}$ while the dominant contribution to
the integral is ${\cal O}(1)$. 

We now consider the null BF scaling with SNR. Taking $b=1$, $k$ scales as
$\rho^{1/2}$, while the integral in the numerator is ${\cal O}(1)$, thus
\begin{equation}
    2\ln B=-\ln\rho+{\cal O}(1)\,,
    \label{eq:app mg BF null}
\end{equation}
where we emphasize the difference in the coefficients of the leading $\ln\rho$
term between Eq.~\eqref{eq:app mg BF null} in this $m_g$ case and
Eq.~\eqref{eq:bf two sided scaling} in the main text.

For the FBF, taking the ratio of the full and powered evidence ratios cancels
the prior normalization and the inverse-curvature factor,
\begin{equation}
    \begin{aligned}
        B^{\mathrm{F}}(b)
        &={}b^{1/4}
        \frac{{\displaystyle\int_0^\infty}
        \exp\Big\{z u^2-u^4/2\Big\}\rmd u}
        {{\displaystyle\int_0^\infty}
        \exp\Big\{\sqrt b\,z u^2-u^4/2\Big\}\rmd u}
        \\
        &\quad\times[1+{\cal O}(\rho^{-1})+{\cal O}(\rho_{\mathrm{train}}^{-1})]\,.
    \end{aligned}
\end{equation}
For $z={\cal O}(1)$, both integrals remain bounded away from zero. Therefore,
the null consistency of the FBF still requires $b\to 0$. In this limit, the
denominator integral can be expanded as
\begin{equation}
    \int_0^\infty e^{\sqrt bzu^2-u^4/2}\rmd u
    =\frac{\Gamma(1/4)}{2^{7/4}}+{\cal O}(\sqrt bz)\,,
\end{equation}
where $\Gamma$ denotes the Gamma function. The FBF can be expressed as 
\begin{equation}
    2\ln B^{\mathrm{F}}(b)=\frac12\ln b+{\cal O}(1)\,.
    \label{eq:app mg FBF null}
\end{equation}
The training-fraction choices in Sec.~\ref{subsec:training fraction scaling}
also apply to this case.  For the zero-noise GR injection in
Fig.~\ref{fig:asymptotic comparison}, $\hat\lambda_{\mathrm{II}}=0$, $l=1$, and
$z=0$, so the integrals in both the numerator and denominator cancel exactly,
leaving only the ${\cal O}(\rho^{-1})$ and ${\cal
O}(\rho_{\mathrm{train}}^{-1})$ corrections
\begin{equation}
    2\ln B^{\mathrm{F}}(b)
    =\frac12\ln b+{\cal O}(\rho^{-1})+{\cal O}(\rho_{\mathrm{train}}^{-1})\,,
\end{equation}
which means the ${\cal O}(1)$ noise term is removed. 

If noise places the unconstrained best-fit point at $\lambda<0$, the physical
maximum-likelihood point lies at $\lambda=0$ and $l=1$. The evidence integrals
above retain the same form, with $z$ replaced by
\begin{equation}
    z=\sqrt{[(G^{\mathrm{II}})^{-1}]^{\lambda\lambda}}\,
    \partial_\lambda\ln L_{\mathrm{II}}
    (\hat{\bmt}_{\mathrm{I}},0)={\cal O}(1)\,,
\end{equation}
and the leading BF and FBF scalings in Eqs.~\eqref{eq:app mg BF null}
and~\eqref{eq:app mg FBF null} remain unchanged.

More generally, for GR injections at $x=0$, if the leading waveform correction
is proportional to $x^\nu$ and the physical parameter $x$ has a uniform prior,
one finds that 
\begin{equation}
    \begin{aligned}
        2\ln B=-\frac{2}{\nu}\ln\rho+{\cal O}(1)\,,\quad
        2\ln B^{\mathrm{F}}(b)=\frac{1}{\nu}\ln b+{\cal O}(1)\,.
    \end{aligned}
\end{equation}
Restricting the integration domain to $x>0$ changes only the ${\cal O}(1)$ terms
and leaves the leading asymptotic coefficients unchanged.

\section{Prior-Range Sensitivity under Partial Fractional Training}
\label{app:partial training}

Figure~\ref{fig:dchi0 training fraction choice} in the main text shows how the
prior-range sensitivity of the FBF decreases with increasing training fraction
$b$. Here, we quantitatively examine this dependence with a simple Gaussian
model and show that the prior-range sensitivity can be substantially reduced
even while the training likelihood remains affected by the prior boundaries.

As shown in Sec.~\ref{app:asymptotic derivations}, the profile likelihood for a
single additional parameter $\lambda$ is locally approximately Gaussian,
\begin{equation}
    L_{\mathrm{II}}(\bmt(\lambda),\lambda)
    \simeq\hat L_{\mathrm{II}}
    \exp\left[-\frac{(\lambda-\hat\lambda_{\mathrm{II}})^2}
    {2\sigma_\lambda^2}\right]\,.
\end{equation}
Motivated by this form, we consider a one-dimensional model $M_{\mathrm{II}}$
with likelihood
\begin{equation}
    L(\lambda)=\hat L
    \exp\left[-\frac{(\lambda-\hat\lambda)^2}{2\sigma^2}\right]\,,
\end{equation}
and a uniform prior $\lambda\sim{\cal U}(-W,W)$. The null model $M_{\mathrm{I}}$
fixes $\lambda=0$. We assume that the full likelihood is well contained within
each prior range considered, $W-|\hat\lambda|\gg\sigma$.  The posterior is
therefore nearly unchanged as the prior width is varied, as in the regime
considered in the main text. However, the training likelihood $L^b$ has a larger
effective width $\sigma_{\mathrm{train}}=\sigma/\sqrt b$, which may still be
comparable to the prior range.

Defining the finite-range integral
\begin{equation}
    A_t(W):=\int_{-W}^{W}
    e^{-\frac{(\lambda-\hat\lambda)^2}{2\sigma^2}t}
    \rmd\lambda\,,\qquad 0<t\leq1\,,
    \label{eq:app Gaussian truncation integral}
\end{equation}
the powered evidences of the two models are
\begin{equation}
    Z_{\mathrm{II}}(b)=\frac{\hat L^{\,b}}{2W}A_b(W)\,,
    \qquad
    Z_{\mathrm{I}}(b)=\hat L^{\,b}
    e^{-b\hat\lambda^2/2\sigma^2}\,.
    \label{eq:app Gaussian powered evidence}
\end{equation}
Since the full likelihood is well contained within all prior ranges considered,
we replace $A_1(W)$ by $\sqrt{2\pi}\sigma$ in the following calculations, while
retaining the finite boundaries of the training integral $A_b(W)$.  Subsequent
equalities are understood within this approximation, which is independent of the
training fraction $b$. The BF and FBF then take the forms
\begin{align}
    B&=\frac{A_1(W)}{2W}e^{\hat\lambda^2/2\sigma^2} = \frac{\sqrt{2\pi}\sigma
    e^{\hat\lambda^2/2\sigma^2}}{2W}
    \,,\\
    B^{\mathrm{F}}(b)&=
    \frac{A_1(W)}{A_b(W)}e^{(1-b)\hat\lambda^2/2\sigma^2}=
    \frac{\sqrt{2\pi}\sigma e^{(1-b)\hat\lambda^2/2\sigma^2}}{A_b(W)}\,.
\end{align}
The ordinary BF retains its $W^{-1}$ dependence, whereas the remaining
prior-width dependence of the FBF is determined by the training integral
$A_b(W)$.

To express the boundary effects compactly, we define
\begin{equation}
    r:=\frac{W}{\sigma_{\mathrm{train}}}=\frac{\sqrt b\,W}{\sigma}\,,
    \qquad a:=\frac{\hat\lambda}{W}\,.
    \label{eq:app Gaussian dimensionless variables}
\end{equation}
Here, $r$ is the ratio of the prior half-width to the training width, and $a$ is
the normalized displacement of the peak from the prior center, with $|a|<1$.
Using the standard normal cumulative distribution function $\Phi$, the fraction
of the training Gaussian contained within the prior range is
\begin{equation}
    C(r,a):=\Phi\bigl(r(1-a)\bigr)+\Phi\bigl(r(1+a)\bigr)-1\,.
    \label{eq:app Gaussian enclosed fraction}
\end{equation}
We then have $A_b(W) = \sqrt{2\pi}\sigma_{\mathrm{train}}C(r,a)$ and can rewrite
the FBF as
\begin{equation}
    2\ln B^{\mathrm{F}}(b)
    =2(1-b)\ln l+\ln b-2\ln C(r,a)\,,
    \label{eq:app Gaussian asymptotic FBF}
\end{equation}
where $l$ is the LR and $2\ln l=\hat\lambda^2/\sigma^2$ in this Gaussian model.
Note that the first two terms reproduce the asymptotic expression in
Eq.~\eqref{eq:fbf asymptotic}, while the full expression does not require the
asymptotic limits $b\to0$ and $\rho_{\mathrm{train}}\to\infty$, since the last
term $-2\ln C(r,a)$ retains the finite-training boundary effects.

We first consider the limiting behavior of this FBF as $b$ is varied.  $C(r,a)$
is a monotonically increasing function of $r$ for fixed $a$, and thus increases
monotonically with $b$ for fixed data and prior range.  When $b\to0$, $r\to0$
and $C(r,a)\to0$. In this limit, the training likelihood is effectively flat
across the prior range, so $A_b(W)\to2W$ and the FBF approaches the ordinary BF.
As $r$ (or $b$) increases, the training likelihood narrows and $C(r,a)$
increases. Once the distances from the peak to both boundaries are much larger
than the training width, $r(1-|a|)\gg1$, $C(r,a)\to1$ and the boundary
correction becomes negligible, corresponding to the well-trained prior limit.
Partial training describes the continuous transition between these limits.

\begin{figure}[t]
\centering
\includegraphics[width=0.48\textwidth]{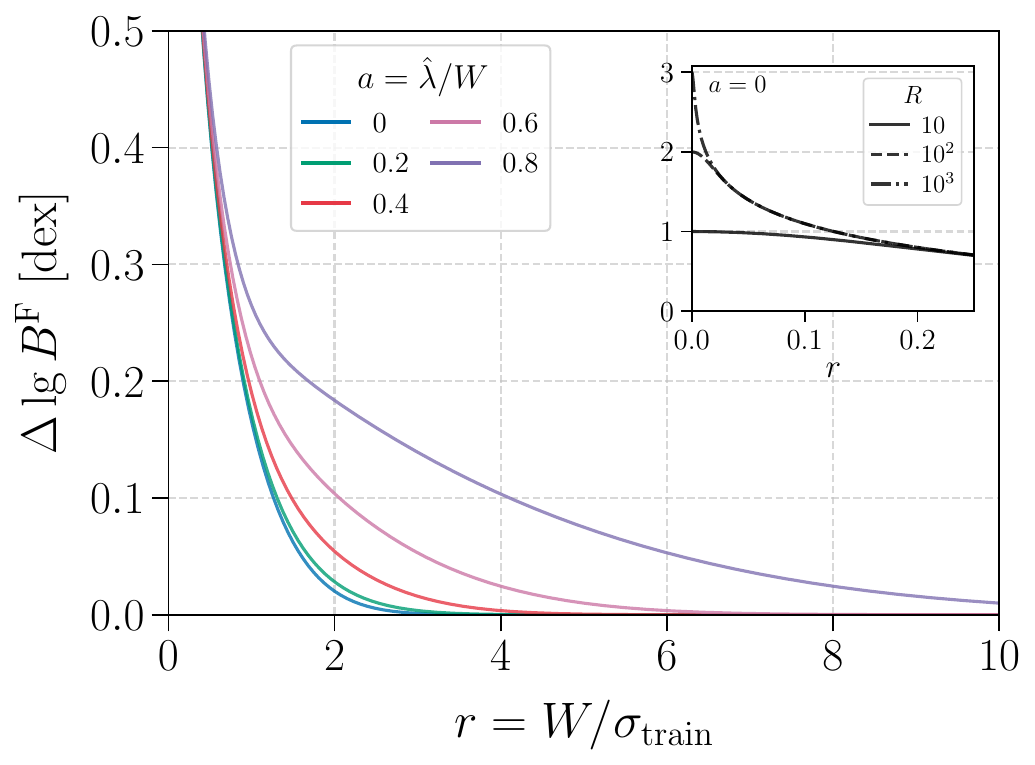}
\caption{Prior-width dependence of the FBF in the Gaussian model, assuming that
the full likelihood is well contained within the narrowest prior.  The main
panel shows $\Delta\ln B^{\mathrm{F}}/\ln10$ from Eq.~\eqref{eq:app Gaussian
prior spread} for $R=100$ as a function of the ratio between the prior
half-width and the training-likelihood width. Colors denote the normalized peak
locations $a=\hat\lambda/W=0, 0.2, 0.4, 0.6, 0.8$. The inset fixes $a=0$ and
compares $R=10,100,1000$ at small $r$, with line styles distinguishing the
prior-width spread for different families.}
\label{fig:partial training prior spread}
\end{figure}

We now evaluate the variation of the FBF across a prior family. Consider two
priors with half-widths $W$ and $RW$, representing the minimum and maximum
half-widths in a family of uniform priors with $R$ being the prior-width spread.
For fixed data and $b$, $C(r,a)$ increases monotonically with $W$, so the FBF
decreases. Broadening the prior from $W$ to $RW$ changes $r$ to $Rr$ and $a$ to
$a/R$. The maximum spread of the logarithmic FBF across the prior family is
therefore
\begin{equation}
    \begin{aligned}
        \Delta\ln B^{\mathrm{F}}
        &=\ln B^{\mathrm{F}}(b;W)-\ln B^{\mathrm{F}}(b;RW)\\
        &=\ln\frac{C(Rr,a/R)}{C(r,a)}\,.
    \end{aligned}
    \label{eq:app Gaussian prior spread}
\end{equation}
From the definition of $C(r,a)$, we have $C(r,a)< C(Rr,a/R)<1$, so the FBF
spread
satisfies
\begin{equation}
    0<\Delta\ln B^{\mathrm{F}}< -\ln C(r,a)\,.
\end{equation}
This upper bound is determined only by the narrowest prior and decreases
monotonically with $r$. As a simple illustration, we consider a centered peak,
$a=0$, and expand for large $r$,
\begin{equation}
    0\leq\Delta\ln B^{\mathrm{F}}\leq-\ln C(r,0) = \sqrt{\frac{2}{\pi}}\,
    \frac{e^{-r^2/2}}{r} \left[1+{\cal O}(r^{-2})\right]\,.
    \label{eq:app Gaussian prior spread bound}
\end{equation}
Clearly, the upper bound decreases rapidly with $r$ as a Gaussian tail, and the
FBF spread can be small for even modest $r$. At $r=1$, the narrowest prior
contains only about $68.3\%$ of the training Gaussian likelihood, yet the FBF
spread is bounded by approximately $0.17\,\mathrm{dex}$. 

In Fig.~\ref{fig:partial training prior spread}, we show how the FBF spreads in
Eq.~\eqref{eq:app Gaussian prior spread} decrease with increasing $r$. The
prior-width ratio is chosen to be $R=100$, which means the ordinary BF would
vary by two orders of magnitude across the prior family.  However, for all
considered peak locations $a$, the FBF spreads decrease rapidly with increasing
$r$.  For all peak locations considered in the figure, the spread at $r=1$ is
below $0.3\,\mathrm{dex}$, corresponding to less than a factor of two in the
FBF, even though the training standard deviation equals the narrowest prior
half-width. For fixed $r$, the spread is larger for peaks further from the prior
center, since the nearest boundary is only $r(1-|a|)$ training standard
deviations from the peak.  In the inset, we fix $a=0$ and compare different
families with $R=10,100,1000$.  We find that the three curves all approach $\lg
R$ ( the spread of the ordinary BF ) at small $r$, after which the three curves
rapidly approach one another. This convergence occurs because $\ln C(Rr,0)$
approaches $0$ even faster than $\ln C(r,0)$, so the values of $\Delta\ln
B^{\mathrm{F}}$ for different $R$ approach the same upper bound $-\ln C(r,0)$. 

Summarizing these results, fractional training can substantially reduce the FBF
spread across a prior family even when the training-likelihood width remains
comparable to the prior range. This Gaussian example provides a simple analytic
interpretation for the $b$ scan of the 0PN test in Fig.~\ref{fig:dchi0 training
fraction choice}, where a training SNR near the detection threshold already
reduces the FBF spread from about 2 dex to ${\cal O}(0.1)$ dex. As a more
quantitative comparison, we consider the GR injection
($\delta\hat{\varphi}_0=0$) in Fig.~\ref{fig:dchi0 zn 001}, for which a local
Fisher estimate gives a training width $\sigma_{\mathrm{train}}\simeq0.106$ at
$b=1\%$.  The narrowest prior with $W=0.1$ gives $r\simeq0.945$ and $a=0$.
Equation~\eqref{eq:app Gaussian prior spread} then gives a spread of
approximately $0.18\,\mathrm{dex}$ for $R=100$, comparable to the numerical
spread of $0.14\,\mathrm{dex}$ across the five prior widths.  Using the same
local width and taking the peak at the injected value for the highlighted
$\delta\hat{\varphi}_0=0.03$ case gives $a\simeq0.3$ and an estimated spread of
$0.20\,\mathrm{dex}$, compared with the numerical spread of
$0.16\,\mathrm{dex}$.

\section{Supplementary Results at a Larger Training Fraction}
\label{app:stronger training}

\begin{figure*}[t]
\centering
\includegraphics[width=0.9\textwidth]{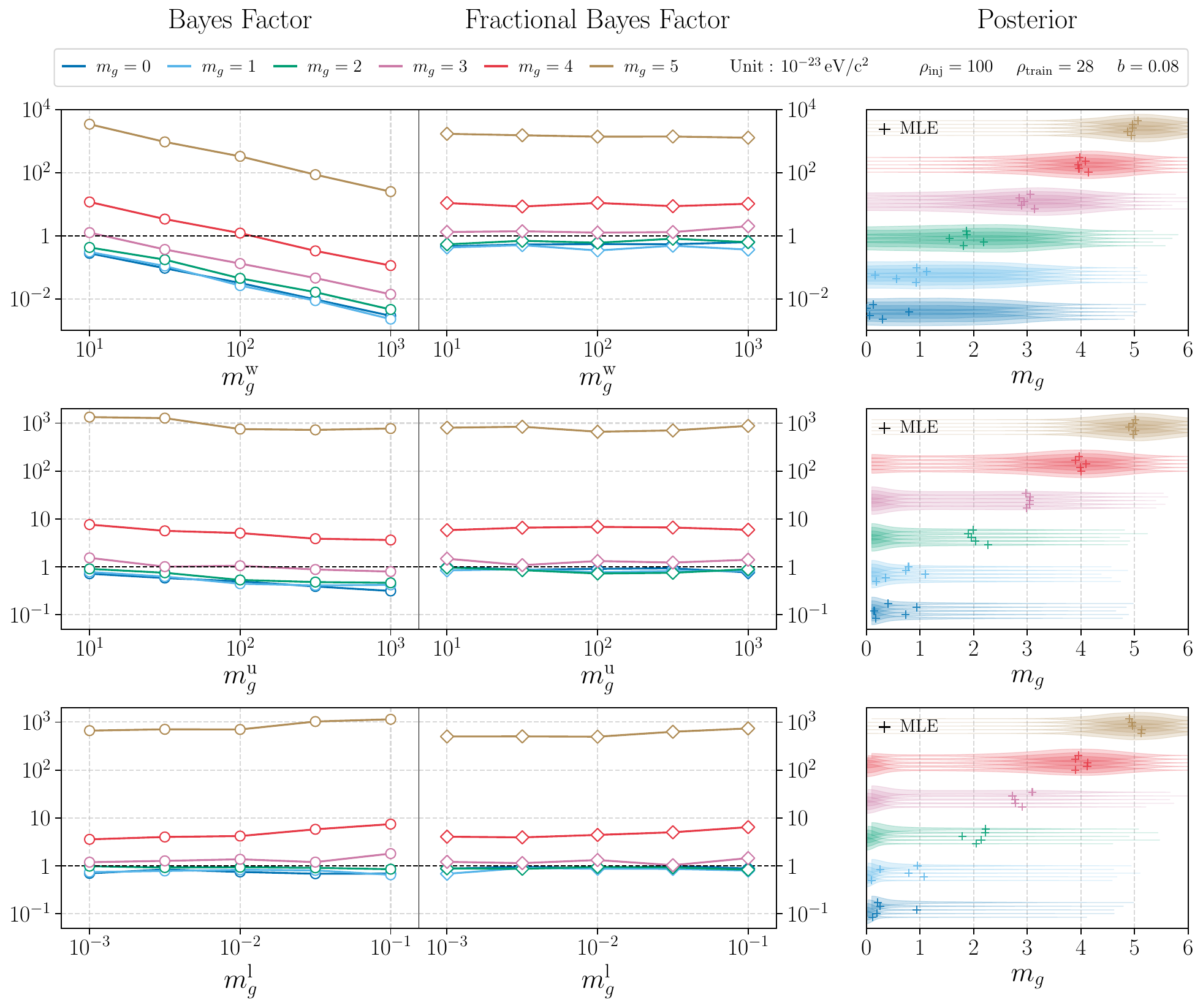}
\caption{Similar to Fig.~\ref{fig:mg prior}, but with a training fraction
$b=8\%$, corresponding to a training SNR of $\rho_{\mathrm{train}}=28$.
}
\label{fig:mg zn 008}
\end{figure*}

As a supplement to the $b=1\%$ results in the main text, Fig.~\ref{fig:dchi0 zn
008} shows results from independent sampling runs with $b=8\%$, using the same
injection settings and prior ranges in the 0PN tests.  This choice corresponds
to a training SNR of approximately $28$.  Compared with the $b=1\%$ results, the
spread of the FBF across prior widths is generally reduced, and the FBFs show a
slight overall upward shift. Fig.~\ref{fig:mg zn 008} shows the corresponding
massive-graviton results. Averaging the FBF over the five prior ranges for each
injection and prior family, we find that the means at $b=1\%$ and $b=8\%$ differ
by less than a factor of two.

\begin{figure*}[t]
\centering
\includegraphics[width=0.9\textwidth]{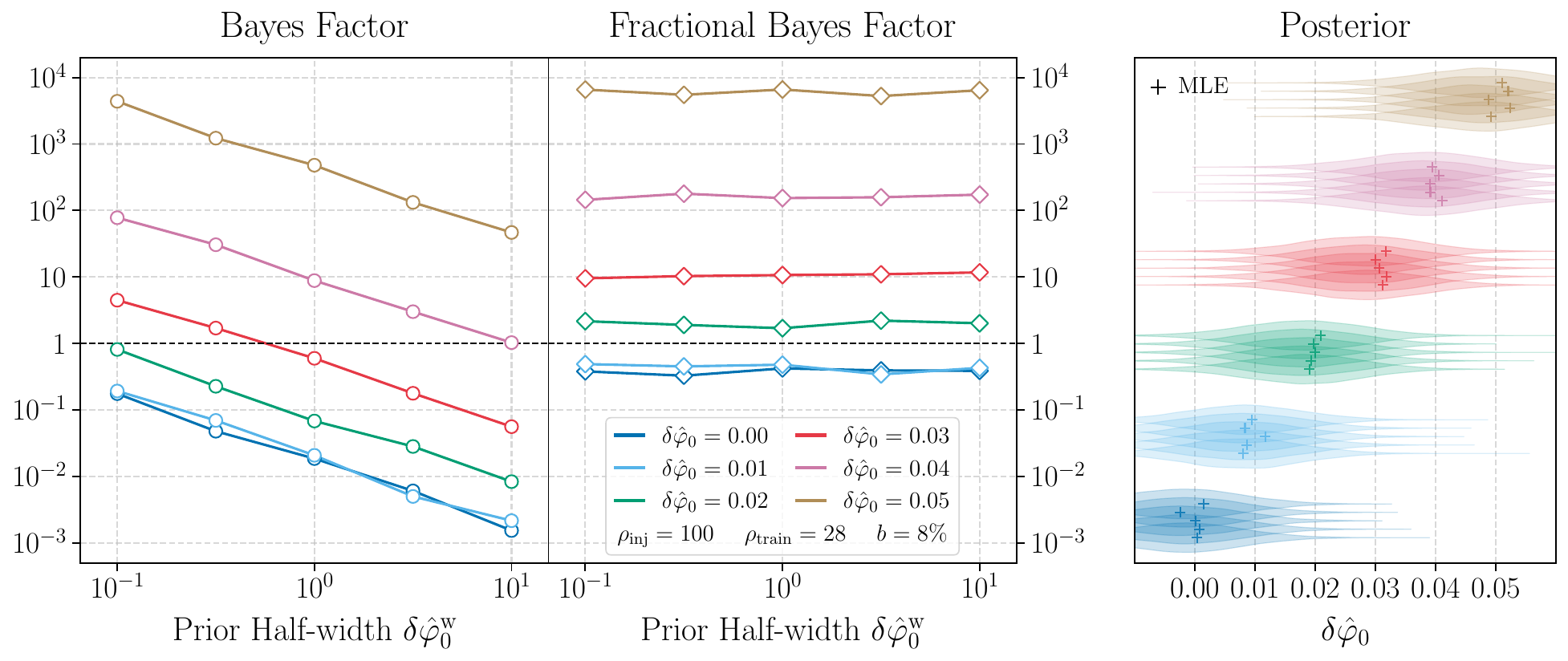}
\caption{Similar to Fig.~\ref{fig:dchi0 zn 001}, but with a training fraction
$b=8\%$, corresponding to a training SNR of $\rho_{\mathrm{train}}=28$.
}
\label{fig:dchi0 zn 008}
\end{figure*}

\end{document}